\documentclass[10pt,reqno]{amsart}
\usepackage[a4paper,textwidth=143mm,textheight=240mm,centering,headsep=7mm]{geometry}
\usepackage{amssymb,url,mathrsfs,mathtools,indentfirst,microtype,needspace}
\mathtoolsset{showonlyrefs}
\usepackage[numbers,sort&compress]{natbib}
\usepackage{xcolor}
\usepackage[colorlinks=true,bookmarks=true,pdfstartview=FitH,
  pagebackref=true,linktocpage=true,linkcolor=magenta,
  citecolor=blue,urlcolor=black]{hyperref}

\newtheorem{theorem}{Theorem}[section]
\newtheorem{lemma}[theorem]{Lemma}
\newtheorem{proposition}[theorem]{Proposition}
\newtheorem{corollary}[theorem]{Corollary}
\theoremstyle{remark}
\newtheorem{remark}[theorem]{Remark}
\numberwithin{equation}{section}
\newcommand{\R}{\mathbb R}
\newcommand{\C}{\mathbb C}
\newcommand{\ii}{\mathrm i}
\newcommand{\e}{\mathrm e}
\newcommand{\dd}{\,\mathrm d}
\newcommand{\eps}{\varepsilon}
\newcommand{\one}{\mathbf 1}
\newcommand{\rr}{\operatorname{Re}}
\newcommand{\im}{\operatorname{Im}}
\newcommand{\ang}[1]{\langle #1\rangle}

\newcommand{\Id}{\operatorname{Id}}
\newcommand{\ac}{\mathrm{ac}}
\newcommand{\scs}{\mathrm{sc}}
\newcommand{\supp}{\operatorname{supp}}
\newcommand{\br}[1]{\left\langle #1\right\rangle}

\hypersetup{pdfauthor={Anh Tuan Duong and Dao Trong Quyet},
pdftitle={On the absence of embedded eigenvalues for the magnetic Stark Hamiltonian in dimension three}}
\title[The magnetic Stark Hamiltonian in dimension three]
{On the absence of embedded eigenvalues for the magnetic Stark Hamiltonian in dimension three}
\author[A.~T.~Duong]{Anh Tuan Duong}
\address{Anh Tuan Duong, Faculty of Mathematics and Informatics,\newline
Hanoi University of Science and Technology, 1 Dai Co Viet, Bach Mai, Hanoi, Vietnam}
\email{tuan.duonganh@hust.edu.vn}

\author[D.~T.~Quyet]{Dao Trong Quyet}
\address{Dao Trong Quyet, Academy of Finance, Ha Noi, Viet Nam}
\email{daotrongquyet@hvtc.edu.vn}
\date{}
\allowdisplaybreaks[2]
\begin{document}

\begin{abstract}
In this paper, we study the absence of embedded eigenvalues for the
magnetic Stark Hamiltonian in dimension three
\[
 H_{B,\varepsilon,V}=\left(D_x-\frac B2y\right)^2+
 \left(D_y+\frac B2x\right)^2+D_z^2+\varepsilon x+V(X)
 \mbox{ in }L^2(\R^3).
\]
For every $B,\varepsilon>0$ and every real bounded potential $V$
of compact support, we prove that the spectrum is purely absolutely
continuous and coincides with $\R$. More generally, suppose that
$V$ is invariant under rotations about the magnetic axis outside a
ball and
\[
 |V(X)|\le C\langle X\rangle^{-1/2}
          [\log(\e+\langle X\rangle)]^{-\mu}.
\]
Then there are no eigenvalues if $\mu>1/2$, and the spectrum is
purely absolutely continuous and equals $\R$ if $\mu>1$.
For potentials satisfying $|V(X)|\le C\langle X\rangle^{-\rho}$,
$\rho>1/2$, we prove pure absolute continuity under
quantitative angular conditions outside a ball.  Our results give the positive answer to the Dimassi-Petkov conjecture in dimension three.
\end{abstract}

\maketitle

\section{Introduction}

Let $B>0$ and $\varepsilon>0$. In this paper, we are interested in the
eigenvalue problem
\[
 \left(D_x-\frac B2y\right)^2u+
 \left(D_y+\frac B2x\right)^2u+D_z^2u+(\varepsilon x+V)u
 =\lambda u\mbox{ in }\R^3,
\]
where $X=(x,y,z)$, $D=-\ii\nabla$, $\lambda\in\R$ and
$0\ne u\in L^2(\R^3)$. We denote the operator on the left by
$H=H_{B,\varepsilon,V}$ and write $H_0=H-V$. Throughout the paper, we always assume that 
$V\in L^\infty(\R^3;\R)$ is measurable. 

The free spectrum is purely absolutely continuous and equals $\R$.
If $V$ tends to zero at infinity, it is relatively compact with
respect to $H_0$, and
\[
 \sigma_{\rm ess}(H)=\sigma_{\rm ess}(H_0)=\R.
\]
 Thus, every eigenvalue is embedded in
the essential spectrum. We are interested in excluding such
eigenvalues without assumptions on the sign or size of $V$.

For the ordinary Stark operator, without a magnetic field,
Avron and Herbst \cite{AH} studied
\[
 -\Delta_X+E\cdot X+V(X)
 \mbox{ in }L^2(\R^3),E\in\R^3\setminus\{0\},
\]
and proved absence of bound states and existence of wave operators
under suitable assumptions. Adachi, Itakura, Ito and Skibsted
\cite{AIIS} later considered
\begin{gather*}
 -\tfrac12\Delta_{(x,y)}-x+q(x,y)
 \mbox{ in }L^2(\R^d),
 (x,y)\in\R\times\R^{d-1},d\ge2,
\end{gather*}
where $q$ is the perturbing potential. They established a Rellich
theorem, a limiting absorption principle and radiation condition
bounds under their assumptions on $q$.

For crossed fields, the planar magnetic Stark model
\[
 (D_x-By)^2+D_y^2+\eps x+V(x,y)
 \mbox{ in }L^2(\R^2)
\]
has finite point spectrum under the decay and regularity
assumptions of Dimassi and Petkov \cite[Corollary~1]{DP}.
Assel, Dimassi and Fern\'andez \cite[Corollary~3]{ADF} gave a
further finiteness criterion involving decay of the derivative
in the electric direction. Dimassi and Petkov also formulated an
absence conjecture after Corollary~1 of \cite{DP}.

An absence result under a support restriction was proved by
Dimassi, Kawamoto and Petkov \cite{DKP} for the normalization
\[
 (D_x+y)^2+D_y^2+x+V(x,y)
 \mbox{ in }L^2(\R^2).
\]
Their hypotheses require regularity and weighted bounds on the
electric-direction derivative, together with
\[
 \supp V\subset\{(x,y):|y|\le\eta_0\},
\]
where $\eta_0>0$ is sufficiently small in terms of the potential
bounds. The width of the support is therefore part of the
quantitative assumptions.

Planar magnetic Stark operators have also been studied through resonances.
Wang \cite{Wang92} and Dimassi and Petkov \cite{DP04} considered
the planar model of Dimassi and Petkov displayed above in the strong magnetic field regime.
For weak electric fields, Ferrari and Kova\v{r}\'{\i}k \cite{FK}
obtained bounds on resonance widths for
\[
 (D_x+By)^2+D_y^2-Fx+V(x,y)
 \mbox{ in }L^2(\R^2),
\]
as $F\downarrow0$, where $F>0$ is the electric-field strength,
under analyticity and localization assumptions.
Kameoka and Yoshida \cite{KY} studied the semiclassical model
\[
 \tfrac12(hD_x+By)^2+\tfrac12(hD_y)^2+x+V(x,y)
 \mbox{ in }L^2(\R^2)
\]
with fixed $B>0$ and $h\downarrow0$. Under exterior analyticity
and potential-well assumptions, they related shape resonances to
eigenvalues of a reference operator.

For the planar crossed-field model of Dimassi and Petkov,
\cite{DPshift} obtained a trace representation and limiting
absorption estimates in their study of the spectral shift function. For nonconstant magnetic
fields, Duong \cite{Duong17} established a trace formula for
\begin{gather*}
 (hD_\xi-\mathcal A(\xi'))^2+\xi_1+V(\xi)
 \mbox{ in }L^2(\R^n),\\
 \xi=(\xi_1,\xi')\in\R\times\R^{n-1},h>0,
\end{gather*}
where $\mathcal A(\xi')$ is the magnetic vector potential,
independent of $\xi_1$. Under smoothness
and decay assumptions, this gives high-energy and semiclassical
asymptotics of the spectral shift function.

The evolution in crossed fields was studied by Adachi and Kawamoto
\cite{AK} for
\[
 \frac{1}{2m}\left(D_\xi-\frac{qB}{2}(-\xi_2,\xi_1)\right)^2
 -qE(t)\cdot\xi+V(\xi)
 \mbox{ in }L^2(\R^2),
\]
where $\xi=(\xi_1,\xi_2)\in\R^2$, $m,B>0$,
$q\in\R\setminus\{0\}$, $E(t)\in\R^2$, and $V$ is independent
of time. They obtained an Avron--Herbst type formula for the free
propagator and studied wave operators, including asymptotic
completeness for a class of regular short-range potentials when
$E(t)$ is constant.

For the same model with $E(t)\equiv E\in\R^2\setminus\{0\}$,
Adachi and Tsujii \cite[Theorem~1.2]{AT} proved absence of
eigenvalues in dimension two under their $C^2$ decay assumptions. This gave the positive answer to the Dimassi-Petkov conjecture in two dimensional case. 
 Nevertheless, very recently, we have a counter-example confirming the existence of embedded eigenvalue of the Stark Hamiltonian in two dimension \cite{DQ}.

In this paper we answer the following question inspired by the  Dimassi and Petkov conjecture in dimension three:

\emph{Can a real bounded potential of compact support produce an
embedded eigenvalue in dimension three when the electric and
magnetic fields are perpendicular?}

Corollary~\ref{main:compact} gives a negative answer for every
$B,\eps>0$, with no restriction on the sign or size of $V$ or on
the diameter of its support. We obtain this conclusion from a
result that only requires axial symmetry outside a ball.
We use $\langle\xi\rangle=(1+|\xi|^2)^{1/2}$ for scalars
or vectors and $\e=\exp(1)$. The allowed decay is
$\langle X\rangle^{-1/2}$ with a logarithmic improvement.

Our first result in this paper is as follows.
\begin{theorem}\label{main:log}
Let $V\in L^\infty(\R^3;\R)$, and $B,\eps>0$. Suppose that, for some $C_0,R_0>0$
and a measurable function $W$,  we have 
\begin{equation}\label{main:exterior}
 V(x,y,z)=W\big((x^2+y^2)^{1/2},z\big)
 \mbox{ for }|X|>R_0
\end{equation}
and
\begin{equation}\label{main:logbound}
 |V(X)|\le C_0\langle X\rangle^{-1/2}
     [\log(\e+\langle X\rangle)]^{-\mu}.
\end{equation}
If $\mu>1/2$, then $\sigma_{\rm p}(H)=\varnothing$.
If $\mu>1$, then
\begin{equation}\label{pure}
 \sigma(H)=\sigma_{\rm ac}(H)=\R,
 \sigma_{\rm p}(H)=\sigma_{\rm sc}(H)=\varnothing .
\end{equation}
\end{theorem}

For every $\rho>1/2$ and $\mu>1$, we have
\[
 t^{-\rho}\le C_{\rho,\mu}t^{-1/2}
              [\log(\e+t)]^{-\mu}(t\ge1).
\]
Thus, \eqref{pure} also holds under \eqref{main:exterior} and
$|V(X)|\le C\langle X\rangle^{-\rho}$, $\rho>1/2$.
A compactly supported potential satisfies the exterior symmetry
condition with $W=0$, giving the following consequence.

\begin{corollary}\label{main:compact}
For every real bounded compactly supported potential $V$,
\eqref{pure} holds for all $B,\eps>0$.
\end{corollary}

We next allow angular dependence at infinity. Assume that, for
some $C_0>0$ and $\rho>1/2$,
\begin{equation}\label{real}
 |V(X)|\le C_0\langle X\rangle^{-\rho}.
\end{equation}
Put $(x,y)=R(\cos\varphi,\sin\varphi)$ and
$r=\langle R\rangle$.
The following condition permits rough angular dependence on one
region and controls it by holomorphic extension or finitely many
weak angular derivatives on the remaining circles.

For $1/2<s\le1$, we set $w_s=r+\langle z\rangle^s$.
On a rotation invariant set $\Omega$, we say that $\mathcal A_s$
holds if, on almost every circle in $\Omega$, at least one of the
following alternatives holds with fixed positive constants
$C_1,A_1,d_1,b_1$:
\begin{enumerate}
\item[(i)] $r^{3/2}\le C_1w_s\log(\e+\langle X\rangle)$.
\item[(ii)] The function $V(R,\cdot,z)$ extends holomorphically to
$|\im\varphi|<b_1/w_s$, with modulus at most
$C_1\langle X\rangle^{-\rho}$.
\item[(iii)] Its weak angular derivatives satisfy
\[
 \|\partial_\varphi^j V(R,\cdot,z)\|_\infty
 \le C_1A_1^j(j!)^3\langle X\rangle^{-\rho},
 0\le j\le d_1\sqrt r,j\in\mathbb Z.
\]
\end{enumerate}
Notice that alternative (i) imposes no restriction on the angular
dependence on the indicated circles. If $V$ is axially symmetric,
all its angular derivatives of positive order vanish. Hence, (iii)
holds, without any regularity assumption in $R,z$.

Our second result in this paper is given in the following theorem.
\begin{theorem}\label{main:ang}
Suppose \eqref{real} holds and $\mathcal A_s$ holds outside a ball
for some $1/2<s<\min(\rho,1)$. Then  we obtain \eqref{pure}.

\end{theorem}

For example, let $\rho>1/2$ and
\[
 V(X)=\langle X\rangle^{-\rho}
       \big(g_0(R,z)+g_1(R,z)\cos\varphi\big),
\]
where $g_0,g_1$ are arbitrary real bounded measurable functions.
Then, for every integer $j\ge0$, we have
\[
 \|\partial_\varphi^jV(R,\cdot,z)\|_\infty
 \le\big(\|g_0\|_\infty+\|g_1\|_\infty\big)
        \langle X\rangle^{-\rho}.
\]
Thus, alternative (iii) holds, and Theorem~\ref{main:ang} gives
\eqref{pure}. No regularity of $g_0,g_1$ in $R,z$ is required.
The value on the axis $R=0$ is immaterial.

Exponential bounds and absence arguments for the nonmagnetic
$N$-body Schr\"odinger operator
\[
 -\Delta_\xi+V(\xi)\mbox{ in }L^2(\R^n)
\]
were developed by Froese and Herbst \cite{FH}. For the planar
constant-field model considered above, Kawamoto \cite{Kaw}
proved, under regularity and Coulomb-type decay assumptions, that
an eigenfunction satisfies
\[
 \e^{a\alpha\cdot\xi}u\in L^2(\R^2),
 \alpha=(E_2/B,-E_1/B),E=(E_1,E_2),
\]
for sufficiently small $a>0$.

Let us  briefly describe the idea of proofs. For an eigenfunction of $H$ under
our hypotheses, we first obtain
polynomial moments without differentiating $V$ as a function.
We use an angular weight that is constant in
$R$ near the modes of small transverse kinetic energy. Its
commutator with $V$ is controlled by its deviation from a scalar
radial weight.

For exponential estimates, we use an auxiliary real axial
function $f$ and pair the conjugated equation with
\[
 -\frac{\eps}{B}\left(\frac y2+\frac{D_x}{B}\right)
 +f(z)D_z+D_zf(z).
\]
The phase is diagonal in the angular modes. Exterior axial
symmetry makes $V$ commute with this phase; under $\mathcal A_s$,
we estimate $V_F=\e^FV\e^{-F}$ on each circle instead.
On the compact interior, the phase is bounded and local $H^2$
regularity applies. We first choose $f$ so that $|fV|/\sqrt{f'}$ tends
to zero, and then vary its axial scale to obtain
\[
 \e^{d\langle X\rangle}u\in L^2\mbox{ for some }d>0.
\]
This estimate permits removal of the spatial cutoff at each fixed
phase truncation. Removing the phase truncation then increases
the axial exponential rate. For every fixed $T>0$, we obtain in
finitely many steps
\[
 \e^{Tz+\gamma\langle X\rangle}u\in L^2
 \mbox{ for some }\gamma>0.
\]
A scalar axial estimate with $T$ sufficiently large gives $u=0$.

For the continuous spectrum, we use the conjugate-operator method
of Mourre \cite{Mourre}; see also Amrein, Boutet de Monvel and
Georgescu \cite{ABG}. Distributional forms for the translated
potential give Dini continuity of the resolvent commutator.
Sahbani's local theorem \cite{Sahbani} then excludes singular
continuous spectrum; the virial identity and compactness give
local finiteness of the point spectrum.
This spectral argument accounts for the threshold $\mu>1$ in
the pure absolute continuity conclusion of Theorem~\ref{main:log}.

The paper is organized as follows.
Section~\ref{spec:sec} contains the spectral preliminaries.
Sections~\ref{sd:section} and~\ref{vir:sec} establish polynomial
moments and the weighted virial estimate. We prove the initial
exponential estimate in Section~\ref{dec:sec}, then continue the
axial rate and prove Theorem~\ref{main:ang} in
Section~\ref{cont:sec}. Section~\ref{log:sec} gives the proof of
Theorem~\ref{main:log}.

\section{Some preliminary results}\label{spec:sec}

In this section, we establish the spectral criterion used for the
continuous-spectrum conclusions of the main theorems.
We write
\[
 \Pi_x=D_x-\frac B2y,
 \Pi_y=D_y+\frac B2x,p=D_z,
\]
and use the self-adjoint closure of $H_0$ on
$C_c^\infty(\R^3)$. Since $V$ is real and bounded, we have
$D(H)=D(H_0)$. Multiplication by $\exp(\ii Bxy/2)$ transforms
$D_x^2+(D_y+Bx)^2+D_z^2+\eps x+V$ unitarily into $H$.

We write $\mathcal H=L^2=L^2(\R^3;\C)$. The scalar product is
conjugate-linear in the first argument. We use
\[
 \langle u,v\rangle=\int_{\R^3}\overline{u(X)}v(X)\dd X,
 \|u\|=\langle u,u\rangle^{1/2}.
\]
The same norm notation is used for bounded operators. We write
$\|f\|_\infty$ for the essential supremum on the domain under
consideration and $\one_\Omega$ for the characteristic function of
$\Omega$. We put $\Pi=(\Pi_x,\Pi_y)$. For vector-valued expressions,
squared $L^2$ norms are summed over the components. We use the conventions
\[
 [P,Q]=PQ-QP,\{P,Q\}=PQ+QP.
\]
The constant $C>0$ may change from line to line.
The constants are uniform in the cutoff parameters unless a dependence
is explicitly indicated.

We use the graph space $\mathcal G=D(H_0)$ with norm
$\|u\|_{\mathcal G}=\|u\|+\|H_0u\|$ and its dual
$\mathcal G^*$ with pivot space $\mathcal H$.
Derivatives of the measurable potential are interpreted as forms on
$\mathcal G$. Put
\[
 \omega_1(L)=\mathop{\rm ess\,sup}_{|x|\ge L}
                 \ang x^{1/2}|V(x,y,z)|.
\]
\Needspace{12\baselineskip}
The following criterion excludes singular continuous spectrum and gives
local finiteness of the point spectrum. It applies, in particular, when
$|V(X)|\le C\ang X^{-\rho}$ with $\rho>1/2$.

\begin{proposition}\label{spec:main}
Let $V$ be real and bounded. Suppose
\begin{equation}\label{spec:dini}
 \lim_{L\to\infty}\mathop{\rm ess\,sup}_{|X|\ge L}|V(X)|=0,
 \int_1^\infty\omega_1(L)\,\frac{\dd L}{L}<\infty .
\end{equation}
Then
\[
 \sigma_{\rm ess}(H)=\sigma_{\ac}(H)=\R,
 \sigma_{\scs}(H)=\varnothing .
\]
Each compact interval contains at most finitely many eigenvalues
counted with multiplicity.
\end{proposition}

\begin{proof}
Put $c=\eps/B$. The bounded perturbation theorem gives
$D(H)=\mathcal G$.

In the Landau gauge, Fourier transformation in $y,z$ and the
translated Hermite expansion transform $H_0$ into multiplication by
\[
 (2n+1)B-c^2/4-ck+\zeta^2,
  n\ge0, (k,\zeta)\in\R^2.
\]
Finite sequences of $C_c^\infty(\R^2)$ coefficients form a graph
core and have Schwartz inverse transforms. Spatial cutoffs converge
on these transforms in graph norm; after the gauge change,
$C_c^\infty(\R^3)$ is a graph core for $H_0$. The derivative
$-c\ne0$ in $k$ gives purely absolutely continuous spectrum
equal to $\R$.

Local elliptic regularity and Rellich compactness give a compact
map $\mathcal G\to H^1(B)$ for every bounded ball $B$.
Together with $V(X)\to0$, this makes
$V:\mathcal G\to\mathcal H$ compact. Hence,
$\sigma_{\rm ess}(H)=\R$.

Put $m=\ang x$. On the core, we have
\[
 \rr\br{H_0u,m^{-1}u}
 =\|m^{-1/2}(\Pi,p)u\|^2+
 \int\left(\eps x m^{-1}-\tfrac12(m^{-1})''\right)|u|^2\dd X.
\]
Since $|x|m^{-1}\le1$ and $(m^{-1})''$ is bounded, we obtain
\begin{equation}\label{spec:grad}
 \|m^{-1/2}(\Pi,p)u\|^2
 \le C\|u\|\bigl(\|H_0u\|+\|u\|\bigr).
\end{equation}
We also have
\begin{equation}\label{spec:hess}
 \|m^{-1}\Pi_x^2u\|\le C\|u\|_{\mathcal G}.
\end{equation}
On each $B_2(X_j)$, a linear gauge removes the constant magnetic
potential at $X_j$. The remaining magnetic coefficients are
uniformly bounded, so interior elliptic regularity gives
\[
 \|\Pi_x^2u\|_{L^2(B_1(X_j))}
 \le C\bigl(\|H_0u\|_{L^2(B_2(X_j))}
                  +\|mu\|_{L^2(B_2(X_j))}\bigr).
\]
Divide by $m(x_j)$ and sum squares over a covering of bounded
overlap, using $m(x)\asymp m(x_j)$ on $B_2(X_j)$.
The core property extends both estimates to $\mathcal G$.

We now use magnetic translations to construct the commutator form.
The self-adjoint operator $A_{\rm dr}=-(y+\Pi_x/B)$ is determined by
its strongly continuous unitary group
\[
 T_tu(X):=\exp(-\ii tA_{\rm dr})u(X)
       =\exp(\ii ty/2)u(x+t/B,y,z).
\]
The core identity $T_tH_0T_t^*=H_0+ct$ proves, by closure,
that $T_t\mathcal G=\mathcal G$.  Consequently,
\[
 H_t:=T_tHT_t^*=H_0+ct+V_t,
  V_t(X)=V(x+t/B,y,z).
\]
For $R_t=(H_t-\ii)^{-1}$, we have $\|R_t\|\le1$ and
$H_0R_t=1+(\ii-ct-V_t)R_t$. Hence,
$R_t,R_t^*:\mathcal H\to\mathcal G$ are uniformly bounded for $|t|\le1$.
We use the same notation $R_t$ for the dual extension
$\mathcal G^*\to\mathcal H$ furnished by
$R_t^*:\mathcal H\to\mathcal G$.

Define the symmetric form
\[
 Q_t=c+B^{-1}\partial_xV_t,
 \br{v,(\partial_xV_t)u}
       :=-\int V_t\partial_x(\overline v u)\,\dd X.
\]
The Dini assumption and boundedness of $V$ imply
$\|m^{1/2}V\|_\infty<\infty$.  Its translates by bounded
amounts obey the same bound uniformly.  Since
\[
 \partial_x(\overline v u)
 =\ii\bigl(\overline v\Pi_xu-\overline{\Pi_xv}u\bigr),
\]
the forms satisfy
\begin{equation}\label{spec:form}
 |\br{v,Q_tu}|\le C\|v\|_{\mathcal F}\|u\|_{\mathcal F},
 \|u\|_{\mathcal F}:=\|u\|+\|m^{-1/2}\Pi_xu\|.
\end{equation}
Here $\mathcal F$ is the completion of $\mathcal G$ in the
displayed norm. Moreover, for fixed $L$, we have
\[
 \mathop{\rm ess\,sup}_{|X|>A}m^{1/2}|V|
 \le\omega_1(L)+\ang L^{1/2}
       \mathop{\rm ess\,sup}_{|X|>A}|V|.
\]
Letting $A\to\infty$ and then $L\to\infty$ proves that the
left-hand side tends to zero. By \eqref{spec:form}, the exterior
part of $Q_0-c$ is small in form norm. For a ball $B_A$ of radius $A$, the localized derivative form is
\[
 q_A(v,u)=-B^{-1}\int_{B_A}V(X)\partial_x(\overline v u)\dd X.
\]
It is compact from $\mathcal G$ to $\mathcal G^*$ by the compact
embedding $\mathcal G\to H^1(B_A)$ and the boundedness of $V$.
Consequently, $Q_0-c:\mathcal G\to\mathcal G^*$ is compact.

For $|s|,|t|\le1$ and $h=|t-s|$ small, split the
potential before translating:
\[
 V=V_{\rm tail}^{(h)}+V_{\rm core}^{(h)},
 V_{\rm tail}^{(h)}=\mathbf1_{\{|x|\ge h^{-1}\}}V.
\]
Using \eqref{spec:form} and $\|m^{1/2}V\|_\infty<\infty$, we obtain
\begin{align*}
 \|\partial_x(V_{\rm tail}^{(h)})_v\|_{\mathcal G\to\mathcal G^*}
 &\le C\omega_1(h^{-1}),\\
 \|m(V_{\rm core}^{(h)})_v\|_\infty
 &\le Ch^{-1/2},|v|\le1.
\end{align*}
For any measurable $W$ with $mW\in L^\infty$, the identity
\[
 \partial_x^2(\overline w u)
 =-\overline w\Pi_x^2u
    +2\overline{\Pi_xw}\Pi_xu-\overline{\Pi_x^2w}u
\]
gives, by \eqref{spec:grad}--\eqref{spec:hess},
\begin{align*}
 |\br{w,(\partial_x^2W)u}|
 &\le \|mW\|_\infty
 \bigl(\|w\|\|m^{-1}\Pi_x^2u\|
       +\|m^{-1}\Pi_x^2w\|\|u\|\bigr)\\
 &+2\|mW\|_\infty
       \|m^{-1/2}\Pi_xw\|\|m^{-1/2}\Pi_xu\|\\
 &\le C\|mW\|_\infty\|w\|_{\mathcal G}\|u\|_{\mathcal G}.
\end{align*}
By integrating the core derivative over an interval of length $h$
and estimating the two tail endpoints, we obtain
\begin{equation}\label{spec:mod}
 \|Q_t-Q_s\|_{\mathcal G\to\mathcal G^*}
 \le C\bigl(h^{1/2}+\omega_1(h^{-1})\bigr).
\end{equation}
We first test these identities on $C_c^\infty\times C_c^\infty$
and extend them by the uniform form bounds. In particular,
\begin{equation}\label{spec:integrated}
 H_t-H_s=\int_s^tQ_v\,\dd v
 \hbox{in }\mathcal B(\mathcal G,\mathcal G^*).
\end{equation}
By \eqref{spec:mod}, the integral converges in norm. Derivatives
of the cutoff potential are interpreted through the preceding
form identities.

We next establish norm differentiability of the translated resolvent.
Using \eqref{spec:integrated} and the dual resolvent bounds, we get
\[
 R_t-R_s=-R_t\left(\int_s^tQ_v\,\dd v\right)R_s,
 \|R_t-R_s\|\le Ch.
\]
The uniform $\mathcal H\to\mathcal G$ bound and
\eqref{spec:grad}, applied to $(R_t-R_s)f$ and its adjoint
counterpart, give
\begin{equation}\label{spec:weak}
 \|R_t-R_s\|_{\mathcal H\to\mathcal F}
 +\|R_t^*-R_s^*\|_{\mathcal H\to\mathcal F}
 \le Ch^{1/2}.
\end{equation}
To identify the derivative, use the exact remainder
\begin{align*}
 R_t-R_s+(t-s)R_sQ_sR_s
 ={}&-(R_t-R_s)\left(\int_s^tQ_v\,\dd v\right)R_s\\
 &-R_s\left(\int_s^t(Q_v-Q_s)\,\dd v\right)R_s.
\end{align*}
The first term is bounded by $Ch^{3/2}$, using
$R_t^*-R_s^*:\mathcal H\to\mathcal F$ and \eqref{spec:form};
the second is bounded by $Ch(h^{1/2}+\omega_1(h^{-1}))$ by
\eqref{spec:mod}. Hence,
\begin{align}
 R_t'&=-R_tQ_tR_t,\label{spec:Rprime}\\
 \|R_t'-R_s'\|&\le
 C\bigl(h^{1/2}+\omega_1(h^{-1})\bigr).
 \label{spec:res}
\end{align}
For \eqref{spec:res}, vary the three factors in $R_tQ_tR_t$:
the middle difference uses \eqref{spec:mod}, and the outer
differences use \eqref{spec:form} and \eqref{spec:weak}.
No norm continuity of $V_t$ on $L^2$ is required.

From \eqref{spec:res}, we deduce that
\[
 \int_0^1\frac{\|R_t'-R_0'\|}{t}\dd t
 \le C\int_0^1t^{-1/2}\dd t+
 C\int_1^\infty\omega_1(L)\frac{\dd L}{L}<\infty.
\]
Thus, $H\in C^{1+0}(A_{\rm dr})$ in the resolvent sense, and
$\varphi(H)\in C^{1+0}(A_{\rm dr})$ for every
$\varphi\in C_c^\infty(\R)$; see
\cite[Sections~1.3 and~2.1]{Sahbani}.
For a bounded open interval $I$, put $E_I=\mathbf1_I(H)$.
The compactness of $Q_0-c:\mathcal G\to\mathcal G^*$ gives
\[
 E_I[H,\ii A_{\rm dr}]E_I=cE_I+K_I,K_I\text{ compact}.
\]
The $C^1$ virial theorem \cite[Proposition~3.2]{Sahbani}
(see also \cite{ABG}) gives finite total eigenvalue
multiplicity in $I$: an infinite orthonormal sequence of
eigenvectors in $E_I\mathcal H$ would satisfy
$0=c+\br{u_j,K_Iu_j}\to c>0$, which is impossible.
For $\lambda\in I\setminus\sigma_{\rm p}(H)$, shrinking
$J\Subset I$ about $\lambda$ gives $E_J\to0$ strongly and
$\|E_JK_IE_J\|<c/2$. Hence,
\[
 E_J[H,\ii A_{\rm dr}]E_J\ge(c/2)E_J.
\]
By \cite[Theorem~0.1]{Sahbani}, the singular continuous spectrum
is empty on $J$. The remaining finite set in $I$ carries no
singular continuous spectral measure, so
$\sigma_{\rm sc}(H)=\varnothing$.
Since $\sigma_{\rm ess}(H)=\R$ and the point spectrum is
locally finite, every nonempty open interval has a nonzero
absolutely continuous spectral projection. Thus,
$\sigma_{\rm ac}(H)=\R$.
\end{proof}

The polynomial moments require a separate decay assumption,
which we discuss in the next section.
\begin{remark}\label{spec:scope}
The Dini hypothesis in Proposition~\ref{spec:main} is a
spectral hypothesis only.  It does not by itself imply
$\mathop{\rm ess\,sup}_{|X|>A}\ang R^{1/2}|V(X)|\to0$,
the hypothesis used to prove all polynomial moments.
For example, with a nonzero real bounded compactly supported $\chi$, the
potential $V(X)=\chi(x)/\log(\mathrm e+y^2+z^2)$ satisfies
the spectral hypotheses but need not satisfy that moment
hypothesis.  The isotropic power bound with $\rho>1/2$
satisfies both hypotheses.  Eigenfunction decay and eventual
axial symmetry results must retain their separately stated
isotropic decay assumption.
\end{remark}

\section{Polynomial moments for measurable potentials}
\label{sd:section}

In this section, we prove that eigenfunctions have all polynomial moments.
The proof uses an angular weight adapted to the magnetic kinetic
energy and the drift commutator.

Throughout this section, $V$ is bounded, real and measurable;
no angular regularity is assumed. We assume
\begin{equation}\label{sd:hyp}
 \omega(A)=\mathop{\rm ess\,sup}_{|X|>A}r^{1/2}|V(X)|
 \longrightarrow0\mbox{ as }A\to\infty .
\end{equation}
The following theorem supplies the polynomial moments needed for the
weighted identities below; in particular, $|V|\le C\ang X^{-\rho}$
with $\rho>1/2$ suffices.

\begin{theorem}\label{sd:mom}
If $Hu=\lambda u$ with $u\in D(H)$, then, under \eqref{sd:hyp}, we have
\[
 \ang X^s u\in L^2(\R^3)\mbox{ for every }s>0 .
\]
\end{theorem}

We shall prove this theorem after an estimate away from the central
angular modes. Put $K=\Pi_x^2+\Pi_y^2$. We use the orthonormal basis
$e_l(\varphi)=(2\pi)^{-1/2}\e^{-\ii l\varphi}$, $l\in\mathbb Z$,
and write $u=\sum_lu_l(R,z)e_l(\varphi)$. Then
\[
 L=yD_x-xD_y, Le_l=le_l,
 K_l=-\partial_R^2-R^{-1}\partial_R+U_l,
 U_l=(BR/2-l/R)^2 .
\]
Norms of modal expressions include summation in $l$ and
integration against $R\dd R\dd z$.
The operator $S=y+\Pi_x/B$ commutes with $\Pi_x,\Pi_y,p$,
and $\ii[H_0,S]=-c$. Hence, for $v\in C_c^\infty(\R^3)$, we have
\begin{equation}\label{sd:vir}
 c\|v\|^2=2\im\br{(H_0-\lambda)v,Sv}.
\end{equation}
Cutoffs in $z$ extend this identity to $H^2$ functions with
bounded radial support. Eigenfunctions are locally $H^2$.
On unit balls, a squared cutoff in the equation gives
\[
 \|\Pi u\|_{L^2(B_{3/2}(X_0))}
 +\|pu\|_{L^2(B_{3/2}(X_0))}
 \le C\ang{R_0}^{1/2}\|u\|_{L^2(B_2(X_0))}.
\]
Since $|\Pi-D_{x,y}|\le C\ang{R_0}$ there, the equation
and interior regularity for $\Delta$ yield
\begin{equation}\label{sd:local}
 \|u\|_{H^2(B_1(X_0))}
 \le C\ang{R_0}^2\|u\|_{L^2(B_2(X_0))},
  R_0=(x_0^2+y_0^2)^{1/2}.
\end{equation}
Summing over balls of bounded overlap gives $H^2$ regularity
on every cylinder $R<A$, uniformly in $z$.

Fix $s>0$, $N\ge1$, and set
\[
 m(t)=\left(\frac{t}{1+t/N}\right)^s,
 Z_N=\|m(r)u\|.
\]
Uniformly in $N$,
$0\le m'\le C_s m/t$ and $|m''|\le C_s m/t^2$.
For real $w\in C_c^\infty(\R^3)$, the weak equation gives
\[
 \|\Pi(wu)\|^2+\|p(wu)\|^2
 =\int(\lambda-V-\eps x)w^2|u|^2\dd X
   +\|\nabla w\,u\|^2.
\]
Apply this identity to compact cutoffs of $w=m(r)r^{-1/2}$.
The bounds $|x|/r\le1$ and
$|\nabla w|\le C_sm(r)r^{-3/2}$, followed by Fatou's lemma,
give
\begin{equation}\label{sd:base}
 \|m(r)r^{-1/2}\Pi u\|+\|m(r)r^{-1/2}pu\|\le C Z_N.
\end{equation}
Put
\[
 t_l=\frac{2l/B-R^2}{r^{3/2}} .
\]
Away from the central angular modes, the kinetic energy gives
the following stronger estimate.
\begin{lemma}\label{sd:away}
There exists $K_0>1$ such that for all $A\ge2$,
on $\mathcal E_A=\{R>A,\ |t_l|>K_0/3\}$, one has
\begin{equation}\label{sd:ell}
 \|\one_{\mathcal E_A}m(r)\partial_Ru\|+
 \|\one_{\mathcal E_A}m(r)\sqrt r\,u\|
 \le C A^{-1/2} Z_N .
\end{equation}
\end{lemma}
\begin{proof}
Take a cutoff $\eta_l(R)$ equal to one on $\mathcal E_A$
and supported on $R>A/2$, $|t_l|\ge K_0/6$.
It is a product of fixed smooth cutoffs in $R/A,t_l/K_0$.
On its support, $U_l\ge c_1 K_0^2 r$, and
\[
 |\partial_R\eta_l|\le C r^{-1/2},
 |\eta_{l+1}-\eta_l|\le C r^{-3/2}.
\]
Multiply $\eta$ by a cutoff in $R/D$, equal to one up to $D$
and zero beyond $2D$, where $D>A$. The same bounds hold.
Testing with $\eta_l^2m(r)^2u_l$, summing in $l$, and taking
real parts are first justified with a cutoff in $z$; its errors
vanish as the cutoff is removed. Put
\[
 G=\|\eta m\partial_Ru\|+\|\eta m\sqrt{U_l}\,u\|.
\]
The weight and potential terms satisfy
\[
 \|(\eta m)'u\|\le CA^{-1/2}Z_N,
 |\br{Vu,\eta^2m^2u}|\le CA^{-1/2}Z_NG.
\]
Since $x$ shifts the angular index by one and
$\eta_l^2\le2\eta_{l\pm1}^2+Cr^{-3}$,
\begin{align*}
 C\sum_{\pm,l}\int R\eta_l^2m^2|u_l||u_{l\pm1}|\,R\dd R\dd z
 &\le C\|\sqrt r\,\eta m u\|^2+C A^{-2}Z_N^2\\
 &\le C K_0^{-2}G^2+C A^{-2}Z_N^2 .
\end{align*}
The radial kinetic energy identity therefore gives
\[
 G^2\le C K_0^{-2}G^2+C A^{-1/2}Z_NG+C A^{-1}Z_N^2 .
\]
The $\lambda$ term is included in $CK_0^{-2}G^2$, whose
coefficient is independent of $K_0\ge1$.
Choose $K_0$ so that this term is absorbed, uniformly in $D,N$;
then let $D\to\infty$ and use Fatou's lemma.
\end{proof}

We now turn to the proof of the theorem. In the central modes,
we replace $r$ by a function of $L$. The relative change
$O(r^{-1/2})$ allows us to control the commutator with $V$
without angular derivatives.

\begin{proof}[Proof of Theorem~\ref{sd:mom}]
Let $\psi$ be smooth, equal to one on $[-1,1]$, zero off
$[-2,2]$, with $0\le\psi\le1$. Choose $A_0$ large depending
on $K_0$ and a smooth cutoff $\gamma(R)$ equal to zero up
to $A_0$ and one from $2A_0$ onwards. Put
\[
 b_l=\left(r^2+\gamma(R)(2l/B-R^2)\psi(t_l/K_0)\right)^{1/2}.
\]
For large $A_0$, we have $b_l\asymp r$ and
\begin{equation}\label{sd:b}
 |b_l-r|\le C\sqrt r,
 |\partial_R b_l|\le C,
 |\partial_R^2 b_l|\le C r^{-1/2},
 |b_{l+1}-b_l|\le C/r .
\end{equation}
On $|t_l|\le2K_0$, the perturbation of $r^2$ is $O(r^{3/2})$,
while $t_l'=O(r^{-1/2})$ and $t_l''=O(r^{-3/2})$.
Differentiating the expression under the square root proves
\eqref{sd:b}. In the central range,
\[
 b_l=(1+2l/B)^{1/2},
 \partial_Rb_l=0,
 R>2A_0,\ |t_l|\le K_0.
\]

Take $D\ge1$ and use
\[
 M_l=m(b_l)\psi(b_l/D), v=Mu .
\]
For fixed $D$, $M$ has bounded radial support and can be written
\[
 M=m(r)\psi(r/D)+\sum_{l\in J_D}c_l(R)P_l,
 |J_D|<\infty,
\]
where $P_l$ is the angular projection and each $c_l$ is smooth,
supported away from $R=0$. As averages of rotations, the $P_l$
preserve $H^2$ on these cylinders. For fixed $D,N$,
\eqref{sd:local} therefore gives $v\in H^2$, and
\eqref{sd:vir} applies. We shall obtain bounds uniform in both
parameters.
The bounds \eqref{sd:b} and \eqref{sd:base} give
\begin{equation}\label{sd:vb}
 \|v\|+\|r^{-1/2}\Pi v\|\le C Z_N .
\end{equation}
Here the form of $K$ is
$\sum_l(\|\partial_Ru_l\|^2+\|\sqrt{U_l}u_l\|^2)$ and
$|\partial_RM_l|\le Cm(r)/r$.

For $A>2A_0$, we now estimate the three terms in
\[
 (H_0-\lambda)v=-M Vu+[K,M]u+\eps[x,M]u .
\]
The coefficients of the small terms below are independent of
$A,D,N$. Since $m(r)\le r^s$, terms denoted by $C_{A,u}$ are
bounded independently of $D,N$.

Write $MVu=Vv+[M,V]u$. Since $V$ is real,
$\im\br{Vv,yv}=0$. On each circle,
\[
 \|M-m(r)\psi(r/D)\|\le C m(r)r^{-1/2}
\]
by \eqref{sd:b}; hence
\[
 \|[M,V]\|\le Cm(r)r^{-1/2}\|V(R,\cdot,z)\|_\infty.
\]
The $y$ pairing uses this bound and $|y|\le r$; the
$\Pi_x$ pairing uses
$\|r^{-1/2}\Pi_xv\|\le CZ_N$. Splitting at $R=A$ gives
\begin{equation}\label{sd:V}
 |\im\br{M Vu,Sv}|\le C\omega(A)Z_N^2+C_{A,u}Z_N .
\end{equation}
Here and below, the contribution from $R\le A$ is estimated using
\eqref{sd:local} and the boundedness of all coefficients on that cylinder.

In each mode, the kinetic commutator equals
\[
 [K,M_l]u_l=-2(\partial_R M_l)\partial_Ru_l
  -(\partial_R^2 M_l+R^{-1}\partial_R M_l)u_l .
\]
On $R>A$, its support is contained in $\mathcal E_A$.
Since $|\partial_R^2 M_l|\le C m(r)r^{-3/2}$ there,
\eqref{sd:ell} yields
\[
 \|r[K,M]u\|\le C A^{-1/2} Z_N+C_{A,u} .
\]
Use $\|r^{-1}Sv\|\le C Z_N$ by \eqref{sd:vb}.

For the electric commutator, define the nonnegative coefficient
\[
 a_l=\one_{\{R>A,\ |t_l|\le K_0/2\}}
       \frac{m'(b_l)}{B b_l m(b_l)} .
\]
We shall prove that, for some $c_2>0$ independent of $D$,
\begin{equation}\label{sd:x}
 \|r([x,M]u-\ii a yv)\|
 \le C A^{-1/2}Z_N+C_{A,u}
       +C\|\one_{\{r>c_2D\}}m(r)u\|.
\end{equation}
For $|j-l|=1$, the shifts induced by $x,y$ have coefficients
of modulus $R/2$. On the support of $a_l$, the neighboring
indices satisfy $b_j=(1+2j/B)^{1/2}$ when $A$ is large.
For $r\le c_2D$, the cutoff is one, and Taylor's formula gives
\[
 M_j-M_l=(j-l)a_l M_j+O(m(r)r^{-4})
  (|j-l|=1).
\]
Since $[x,L]=\ii y$, the main term is $\ii a yv$, and the
remainder after multiplication by $r$ is bounded by $CA^{-2}Z_N$.
The global bound $|M_j-M_l|\le Cm(r)r^{-2}$ controls
$r>c_2D$. If $a_l=0$ in the remaining exterior region, then
\[
 |t_j-t_l|=\frac{2}{Br^{3/2}}<\frac{K_0}{6},
 |t_j|>\frac{K_0}{3},j=l\pm1,
\]
so \eqref{sd:ell} controls both inputs. This proves \eqref{sd:x}.

The main term has the sign
\[
 \im\br{\ii a yv,yv}=-\|\sqrt a\,y v\|^2\le0 .
\]
Its $\Pi_x$ pairing is bounded using
\[
 \|\sqrt r\,a yv\|\le CA^{-1/2}Z_N,
 \|r^{-1/2}\Pi_xv\|\le CZ_N,
\]
since $0\le a_l\le Cr^{-2}$. Combining
\eqref{sd:vir}--\eqref{sd:x} and \eqref{sd:vb}, then letting
$D\to\infty$ at fixed $N$, gives
\[
 c\|m(b_l)u\|^2\le C(\omega(A)+A^{-1/2}) Z_N^2+C_{A,u}Z_N .
\]
The last term of \eqref{sd:x} vanishes at fixed $N$, since
$m\le N^s$. As $m(b_l)\asymp m(r)$ uniformly in $N$, choose
$A$ large after fixing $K_0,A_0$ and absorb to obtain
$\sup_N Z_N<\infty$. Letting $N\to\infty$ gives
$r^s u\in L^2$ for every $s>0$.

It remains to prove the axial moments. Fix $s>1$, put
$t=\ang z$, and set
\[
 m_N(t)=\left(\frac{t}{1+t/N}\right)^s,
 v_N=m_N(t)u, Z_N=\|v_N\|.
\]
For fixed $N$, the radial moments and \eqref{sd:local}
justify \eqref{sd:vir} for $v_N$. The weighted energy
identity with $m_N(t)r^{-1/2}$ gives
\[
 \|r^{-1/2}\Pi v_N\|+\|r^{-1}Sv_N\|\le C_s Z_N.
\]
Uniformly in $N$, we have
\[
 |\partial_zm_N|+|\partial_z^2m_N|
 \le C_s m_N/t\le C_s m_N^{1-1/s}.
\]
The logarithmic derivative of $m_N^{1-1/s}$ is uniformly
bounded. Thus, \eqref{sd:local}, summed over unit balls,
and Young's inequality give, for every $\eta>0$,
\begin{align*}
 \|r[p^2,m_N]u\|
 &\le C_s\|r^3m_N^{1-1/s}u\|\\
 &\le \eta Z_N+C_{s,\eta}\|r^{3s}u\|.
\end{align*}
Since $V$ is real, $\im\br{Vv_N,yv_N}=0$.
Splitting at $|X|=A$, we obtain
\[
 \|\sqrt r\,Vv_N\|
 \le\omega(A)Z_N+C_{A,s,u},
\]
with an interior constant independent of $N$.
Using $(H_0-\lambda)v_N=-Vv_N+[p^2,m_N]u$
in \eqref{sd:vir}, we get
\[
 cZ_N^2\le C_s(\omega(A)+\eta)Z_N^2
               +C_{A,s,\eta,u}Z_N.
\]
Choose $A$ large and $\eta$ small, then absorb to obtain
$\sup_N Z_N<\infty$. Fatou's lemma gives
$\ang z^s u\in L^2$ for every $s>1$, and hence for
every $s>0$. Together with the radial moments and
$\ang X^s\le C_s(r^s+\ang z^s)$, this proves the theorem.
\end{proof}

\section{A weighted virial estimate}\label{vir:sec}
In this section, we establish a weighted virial estimate for the
exponential decay argument. We combine the angular weight with
an axial phase and control the conjugation errors.
Let $b_l$ be as in the proof of Theorem~\ref{sd:mom} and set
$h_l=b_l^2-1$. Taking $A_0$ larger if necessary, we have
$h_l\asymp R^2$ and
\begin{align}
 |h_l-R^2|&\le C r^{3/2},
 |\Delta_l h_l|\le C,|h_l'|\le CR,
 |h_l''|\le C\sqrt r .\label{vir:h}
\end{align}
Here $\Delta_l$ is the forward difference and primes on $h_l$
refer to $R$. For $R>2A_0$ and $|t_l|\le K_0$, we have $h_l=2l/B$.
Choose a cutoff $\xi_l$ equal to one for $R\ge2A_0$, $|t_l|\ge K_0/2$,
supported on $R>A_0$, $|t_l|\ge K_0/4$, as in Lemma~\ref{sd:away}.
We take $K_0$ and then $A_0$ large enough for all the estimates
below, with $R^2/2\le h_l\le 2R^2$. In particular,
\[
 |\partial_R\xi_l|\le Cr^{-1/2},
 |\Delta_l\xi_l|\le Cr^{-3/2},
 U_l\ge c_1 K_0^2 r\mbox{ on }\supp\xi_l .
\]

For a real bounded diagonal multiplier $g=g_l(R,z)$, $|g|\le C$,
write
\begin{align*}
 A&=H_0-\lambda-g^2,\\
 \mathcal P(v)&=\|r^{-1/2}(\Pi,p)v\|
       +\|\xi\sqrt r\,(\partial_R,p,\sqrt{U_l})v\|
       +\|\xi r v\| .
\end{align*}
We first control the kinetic terms that occur in the conjugation error.
\begin{lemma}\label{vir:kin}
For smooth compactly supported $v$ with finitely many modes, we have
\[
 \mathcal P(v)\le C(\|Av\|+\|v\|).
\]
\end{lemma}
\begin{proof}
Testing with $v/r$ gives the first term as in \eqref{sd:base}.
For the test function $\xi^2 r v$, put
$G=\|\xi\sqrt r\,(\partial_R,p,\sqrt{U_l})v\|$.
Since $|\partial_R(\xi\sqrt r)|\le C$ and
$\|\xi r v\|\le C K_0^{-1}G$, the real part gives
\[
 G^2\le C\|Av\|G+C\|v\|^2+C\|\xi r v\|^2 .
\]
The electric term is bounded by
$C\|\xi r v\|^2+C\|v\|^2$, using
$\xi_l^2\le2\xi_{l\pm1}^2+Cr^{-3}$. Choose $K_0$ large in
terms of the fields and absorb. A bounded zeroth-order term of norm
$D$ does not change this choice, since
\[
 D\|\xi\sqrt r\,v\|^2\le\|\xi r v\|^2+(D^2/4)\|v\|^2 .\qedhere
\]
\end{proof}

We next introduce the axial part of the phase. Let $f$ be smooth and odd,
$0<f'\le1$, with $\|f'''\|_\infty\le c^2/4$, and define
\[
 q(z)=2\int_0^z f(v)\dd v,
 t=(r^2+q(z))^{1/2}, s_l=(b_l^2+q(z))^{1/2}.
\]
Then $f^2\le q\le z^2$, $s_l\asymp t$. For $0<\delta\le1$,
let $\theta(1)=0$ and assume on $v\ge1$ that
\begin{equation}\label{vir:theta}
 0<\theta'(v)\le C\delta,
 v|\theta''(v)|\le C\sqrt{\delta\theta'(v)}.
\end{equation}
We also require $\theta'(w)\asymp\theta'(t)$ for $w$ between
$t$ and any $s_l$, with uniform constants. Put
\[
 F_l=\theta(s_l),a_l=\theta'(s_l)/s_l,
 \alpha=\theta'(t)/t, g_l=\partial_z F_l=a_l f .
\]
Thus, $a_l\asymp\alpha\le C\delta/t$, $|g|\le C\delta$, and
\begin{equation}\label{vir:osc}
 |F_l-F_m|\le C\alpha\min(|l-m|,r^{3/2}).
\end{equation}
Set
\[
 \mathcal B=-cS+\{f,p\},D(v)=\|\sqrt a\,\mathcal B v\|.
\]
In particular, $a$ is diagonal and is placed to the left of
$\mathcal B$.

We next estimate the error in conjugating the free operator.
The same coefficient $a$ occurs in the axial and electric terms.
\begin{lemma}\label{vir:error}
On the test space of Lemma~\ref{vir:kin}, we have
\begin{align}
 \e^F(H_0-\lambda)\e^{-F}v
    &=(A+\ii a\mathcal B)v+\mathcal E v,\notag\\
 \|a^{-1/2}\mathcal E v\|
    &\le C\sqrt\delta\,(\mathcal P(v)+\|v\|).\label{vir:err}
\end{align}
Moreover,
\begin{equation}\label{vir:comm}
 \big|\br{\ii[g^2,\mathcal B]v,v}\big|
 \le C\delta^2\|v\|(\|v\|+\mathcal P(v)).
\end{equation}
\end{lemma}
\begin{proof}
For $a(v)=\theta'(v)/v$, \eqref{vir:theta} gives
$|a'(v)|\le C\sqrt{\delta a(v)}\,v^{-3/2}$.
Consequently,
\begin{align*}
 |\partial_z a_l|&\le C\sqrt{\delta\alpha}\, |f|t^{-5/2},
 &|\partial_R a_l|&\le C\sqrt{\delta\alpha}\,Rt^{-5/2},\\
 |\Delta_l a_l|&\le C\sqrt{\delta\alpha}\,t^{-5/2},
 &|\partial_R F_l|&\le C\alpha R .
\end{align*}
The identity $\{g,p\}=a\{f,p\}-\ii f\partial_z a$ gives the
exact decomposition
\begin{align*}
 \mathcal R_F&=2F_R\partial_R+F_{RR}+R^{-1}F_R-F_R^2,\\
 \mathcal E&=\mathcal R_F+f\partial_z a
       +\eps(\e^F x\e^{-F}-x)+\ii c a y
       +\frac{\ii c}{B}a\Pi_x.
\end{align*}
The terms $f\partial_z a$ and $\ii c a\Pi_x/B$, after division
on the left by $\sqrt a$, are bounded by
$C\sqrt\delta(\|v\|+\mathcal P(v))$. The radial term vanishes
unless $\xi_l=1$ or $R\le2A_0$. Using \eqref{vir:h}, we obtain
\[
 \frac{|F_R|}{\sqrt a}\le C\sqrt{\delta r},
 \frac{|F_{RR}|+R^{-1}|F_R|+F_R^2}{\sqrt a}
 \le C\sqrt\delta(1+\sqrt r).
\]
Thus, $\|a^{-1/2}\mathcal R_Fv\|$
is at most $C\sqrt\delta(\mathcal P(v)+\|v\|)$.

For $|j-l|=1$, the electric difference has coefficient
$\eps R(\e^{F_l-F_j}-1)/2$.
If both indices are central at $R>2A_0$, then
\[
 F_l-F_j=(l-j)a_l/B+O(\sqrt{\delta\alpha}\,t^{-5/2}).
\]
Here the derivative of $\theta((b_l^2+q)^{1/2})$ with respect
to $b_l^2$ is $a_l/2$. Since $[x,L]=\ii y$, the linear term is
$-\ii c a y$, with $a$ on the left. The remaining coefficient,
after division by $\sqrt a$, is bounded by
$CR(\sqrt\delta\,t^{-5/2}+\alpha^{3/2})\le C\sqrt\delta$.
On the remaining pairs, the coefficient is at most
$C\sqrt{\delta r}$. For large $R$, both indices then have
$\xi=1$. Only the shifts $j=l\pm1$ occur, so these coefficient
bounds give \eqref{vir:err} in the angular $\ell^2$ norm.

Finally,
\[
 |f\partial_z(g^2)|\le C\delta^2,
 |\Delta_l(g^2)|\le C\delta^2/t^2,
 |\partial_R(g^2)|\le C\delta^2 R/t^2 .
\]
The commutator with $\{f,p\}$ uses the first bound and that
with $y$ uses the second. Each $\Pi_x\pm\ii\Pi_y$ shifts the
index by one. Moving $g^2$ through it costs the difference of
$g^2$ times the shifted derivative and the radial derivative of
$g^2$ times $v$. Thus,
$\|[g^2,\Pi_x]v\|\le C\delta^2(\mathcal P(v)+\|v\|)$,
which proves \eqref{vir:comm}.
\end{proof}

For fixed $(R,z)$, we denote the operator norm on
$L^2(S^1,\dd\varphi)$ by $\|\cdot\|_\varphi$.
On each circle, set $V_F=\e^F V\e^{-F}$.
To treat bounded measurable $V$ on the interior ball, we first describe
the local action of the phase.
\begin{lemma}[Local action of the angular phase]\label{vir:localphase}
Let $F_l=\theta(s_l)$ be one of the smooth phases above and let
$B_P=\{X:|X|<P\}$, where $P\ge1$. The operators $\e^{F}$ and
$\e^{-F}$ preserve $H^2(B_P)$. On $B_P$, each is a smooth scalar
multiplier plus a finite sum of angular projections followed by
smooth multipliers vanishing near the axis $R=0$.
If $V$ is any bounded measurable potential, $u\in L^2$, and
$v=\e^F u$ is defined locally, then, on $B_P$, we have
\begin{equation}\label{vir:localcore}
 V_Fv=\e^F Vu,
 \|\one_{B_P}a^{-1/2}V_Fv\|
 \le C\|V\|_\infty\e^{CP}
       \sup_{B_P}\alpha^{-1/2}\,\|\one_{B_P}u\|.
\end{equation}
The constant in this estimate depends only on the uniform
constants in the phase assumptions and the construction of $b_l$.
In particular, no angular regularity of $V$ is required on $B_P$.
\end{lemma}
\begin{proof}
Let $P_l$ be the projection onto the angular mode
$(2\pi)^{-1/2}\e^{-\ii l\varphi}$. On $R\le P$, the condition
$b_l\ne r$ implies
\[
 |2l/B-R^2|\le2K_0\ang P^{3/2}.
\]
Only finitely many indices can satisfy this condition; denote
their set by $\mathcal J_P$. With $F_0^{\rm sc}=\theta(t)$,
on $B_P$, we therefore have the exact operator identity
\[
 \e^{\pm F}=\e^{\pm F_0^{\rm sc}}\Id+
 \sum_{l\in\mathcal J_P}
 \big(\e^{\pm F_l}-\e^{\pm F_0^{\rm sc}}\big)P_l.
\]
The coefficients in the sum are smooth Cartesian multipliers
vanishing for $R\le A_0$. The scalar coefficient is smooth at
the axis because $t^2=1+R^2+q(z)$. Each $P_l$ is bounded on
$H^2(B_P)$ as a Fourier average of rotations; this proves the
domain assertion. All these operators commute with $\one_{B_P}$.
Moreover, $q\le z^2$, $b_l\asymp r$ and $\theta'\le C$ give
$\sup_lF_l\le CP$. On each circle in $B_P$,
\[
 \|a^{-1/2}\e^F\|_\varphi
 \le C\alpha^{-1/2}\e^{\sup_lF_l}
 \le C\alpha^{-1/2}\e^{CP}.
\]
Since $\e^{-F}v=u$ locally, multiplication by the bounded
measurable function $V$ gives \eqref{vir:localcore}.
\end{proof}

We now obtain the weighted eigenfunction bound used to prove
exponential decay.
We allow either of the following potential estimates on each exterior
circle.

\begin{proposition}\label{vir:bound}
Let $Hu=\lambda u$, $\|u\|=1$, $v=\e^F u$. Suppose $v$ has all
polynomial moments, with the same property for the first two
derivatives obtained by applying the product rule. Assume that
on almost every circle in $|X|>P$, $P\ge1$, one of the following
two sets of bounds holds, with a sufficiently small $\epsilon_0>0$.
\begin{align}
 \sqrt r\, |V|+\frac{|fV|}{\sqrt{f'}}
     +\alpha^{-1/2}\|V_F-V\|_\varphi
       &\le\epsilon_0 ,\label{vir:one}\\
 \alpha^{-1/2}\|V_F\|_\varphi &\le\epsilon_0 .\label{vir:two}
\end{align}
The choice may vary from circle to circle. For sufficiently small $\delta$,
we have
\begin{equation}\label{vir:out}
 \|v\|+D(v)+\|\sqrt{f'}\,pv\|
 \le C\e^{CP}\left(1+\sup_{|X|\le P}\alpha^{-1/2}\right).
\end{equation}
The constants are uniform for $\lambda$ in a fixed compact interval
and for fixed constants in the phase assumptions.
\end{proposition}
\begin{proof}
Put $Z=\|v\|$, $Y=\|\sqrt{f'}\,pv\|$, $D=D(v)$ and denote
the right side of \eqref{vir:out} by $J_P$, increasing its
constant as needed. By Lemma~\ref{vir:localphase}, the interior
contribution to $\|a^{-1/2}V_Fv\|$ is at most $J_P$.
From the equation
\begin{equation}\label{vir:equation}
 Av=-\ii a\mathcal B v-\mathcal E v-V_Fv
\end{equation}
and Lemmas~\ref{vir:kin} and \ref{vir:error}, we get
\[
 \mathcal P(v)\le C(Z+\sqrt\delta D+J_P)
                         +C\delta\mathcal P(v).
\]
Here $\|V_Fv\|\le C Z+J_P$ in either case.
Absorbing the last term gives
\begin{equation}\label{vir:pen}
 \mathcal P(v)\le C(Z+\sqrt\delta D+J_P).
\end{equation}

Since
$\ii[H_0,\mathcal B]=c^2+4p f'p-f'''$, we obtain
\begin{align*}
 \tfrac34 c^2 Z^2+4Y^2
 &\le -2\im\br{Av,\mathcal B v}
           +C\delta^2 Z(Z+\mathcal P(v))\\
 &\le -2D^2+C\sqrt\delta\,D(\mathcal P(v)+Z)
     +2|\im\br{V_Fv,\mathcal Bv}|
     +C\delta^2 Z(Z+\mathcal P(v)).
\end{align*}
On the circles assigned to \eqref{vir:two}, the potential term
is at most $C\epsilon_0ZD$. On those assigned to
\eqref{vir:one}, this bound holds for $V_F-V$.
Let $\Omega_1$ be the union of the exterior
circles assigned to \eqref{vir:one}. Since $V$ is real,
$\im\br{\one_{\Omega_1}Vv,yv}=0$. The identity
$\{f,p\}=2fp-\ii f'$ gives
\begin{align*}
 |\im\br{\one_{\Omega_1}Vv,\mathcal Bv}|
 &\le C\|\one_{\Omega_1}\sqrt r\,V\|_\infty
            Z\|r^{-1/2}\Pi_xv\|\\
 &+2\|\one_{\Omega_1}fV/\sqrt{f'}\|_\infty ZY
       +\|\one_{\Omega_1}V\|_\infty Z^2\\
 &\le C\epsilon_0Z(\mathcal P(v)+Y+Z).
\end{align*}
This is a decomposition of the pairing, so no derivative of $V$
or of the circle partition occurs. The interior contributes
$CJ_PD$. Insert \eqref{vir:pen} and choose
$\delta,\epsilon_0$ small. Young's inequality gives
\[
 Z^2+Y^2+D^2\le CJ_P^2,
\]
which proves \eqref{vir:out}.

The free identities extend from the test space by spatial
cutoffs, smooth approximation and finite angular projection in
the polynomially weighted $H^2$ norms. Lemma~\ref{vir:localphase}
justifies the local product rule. We then insert
\eqref{vir:equation} in the extended free identity. The factors
$a^{-1/2}$ are controlled by
\eqref{vir:err} and the stated potential bounds.
\end{proof}

\section{Angular conjugation and exponential decay}\label{dec:sec}
In this section, we use the angular assumptions to prove exponential decay
in all three variables. Throughout this section, $V$ satisfies
\eqref{real} with $\rho>1/2$.
For $1/2\le s<1$ and $L\ge1$, define
\begin{equation}\label{f:family}
 f_{s,L}(z)=z(1+z^2/L^2)^{s-1},
 q_{s,L}(z)=\frac{L^2}{s}\big((1+z^2/L^2)^s-1\big).
\end{equation}
For $1/2<s<1$, we have $\|f_{s,L}'''\|_\infty\le C_s/L^2$ and
\begin{align}
 (2s-1)(1+z^2/L^2)^{s-1}
 &\le f_{s,L}'(z)\le(1+z^2/L^2)^{s-1},\notag\\
 |f_{s,L}|/\sqrt{f_{s,L}'}&\le C_{s,L}\ang z^s,
 c_s w_s\le t\le C_{s,L}w_s .\label{f:bounds}
\end{align}
We take $L$ sufficiently large and consider normalized
eigenfunctions. For bounded phases, the moments required in
Proposition~\ref{vir:bound} follow from Theorem~\ref{sd:mom}.
For unbounded phases, they follow from a strict margin in an
exponential estimate already proved. The scalar upper weights
used below have bounded logarithmic gradients, so
\eqref{sd:local} also gives the derivative moments.
On the support of $F_l-\theta(t)$, we have $|l|\le Cr^2$.
Thus, the local decomposition in Lemma~\ref{vir:localphase}
and the bounds \eqref{vir:h} and \eqref{vir:theta} introduce only polynomial
factors in the product rule through order two.

\Needspace{8\baselineskip}
The next lemma controls the angularly conjugated potential for
both the exponential decay and axial continuation arguments.
\begin{lemma}\label{ang:bound}
Suppose $\mathcal A_s$ holds on a circle and a real diagonal
phase satisfies \eqref{vir:osc} with $\alpha w_s\le C\delta$.
Given $1/2<\rho'<\rho$, for sufficiently small $\delta$, we have
\begin{align}
 \|V_F\|_\varphi&\le C\ang X^{-\rho'},\notag\\
 \alpha^{-1/2}\|V_F-V\|_\varphi&\le C\ang X^{1/2-\rho'} .
 \label{ang:two}
\end{align}
\end{lemma}
\begin{proof}
On the fixed circle, write
\[
 V_n=\frac1{2\pi}\int_0^{2\pi}
       V(R,\varphi,z)\e^{\ii n\varphi}\dd\varphi,
 n\in\mathbb Z.
\]
In case (i), subtract a scalar from $F$ on the circle and denote
the resulting diagonal operator by $\widetilde F$. Then
$\|\widetilde F\|_\varphi\le C\alpha w_s\log(\e+\ang X)$.
Using
\[
 \|V_F-V\|_\varphi
 \le 2\|\widetilde F\|_\varphi
       \e^{2\|\widetilde F\|_\varphi}\|V(R,\cdot,z)\|_\infty,
\]
we obtain
\[
 \|V_F-V\|_\varphi\le
 C\alpha w_s\log(\e+\ang X)\ang X^{-\rho+C\delta}.
\]
Since $w_s\le C\ang X$ and
$\sqrt\alpha\,w_s\le C\sqrt{\delta w_s}$, choose
$C\delta<(\rho-\rho')/2$ and absorb the logarithm in the
remaining power of $\ang X$. The first bound follows directly
from $\|V_F\|_\varphi\le
\e^{2\|\widetilde F\|_\varphi}\|V(R,\cdot,z)\|_\infty$.

In case (ii), partition $\mathbb Z$ into blocks of length
$m=\lceil w_s\rceil$ and denote the projections by $P_i$.
Put $\eta=b_1/(2w_s)$. Multiplication by
$V(\varphi\pm\ii\eta)$ has norm at most $C\ang X^{-\rho}$.
Factoring its diagonal exponential weights on the two blocks gives
\[
 \|P_i V P_j\|
 \le C\ang X^{-\rho}\e^{-\eta m(|i-j|-1)}
 \le C\ang X^{-\rho}\e^{-c_2|i-j|}.
\]
Here $b_1/2\le\eta m\le b_1$, so no factor depending on the
block length is lost. On finite Fourier sums, the translated
matrices have entries $\e^{\pm\eta(l-k)}V_{l-k}$, with the sign
chosen according to $i-j$. On the union of the two blocks, $F$ has
oscillation at most $C\alpha m(1+|i-j|)$. Subtracting one
common value of $F$ gives
\[
 \|P_i(V_F-V)P_j\|\le C\ang X^{-\rho}\alpha m(1+|i-j|)
                  \e^{-(c_2-C\delta)|i-j|}.
\]
Schur's test on the blocks gives
\begin{align*}
 \|V_F-V\|_\varphi
 &\le C\alpha m\ang X^{-\rho}
       \sum_{n\in\mathbb Z}(1+|n|)\e^{-(c_2-C\delta)|n|}\\
 &\le C\alpha w_s\ang X^{-\rho},
\end{align*}
provided $C\delta<c_2/2$. Using
$\sqrt\alpha\,w_s\le C\sqrt{\delta w_s}$, we obtain both bounds.

In case (iii), put $n_0=r^{3/2}$. For large $r$, integration by
parts gives, with $c_3>0$,
\[
 |V_n|\le C\ang X^{-\rho}
 \begin{cases}
  \e^{-c_3|n|^{1/3}}&(|n|\le n_0),\\
  \e^{-c_3\sqrt r}(n_0/|n|)^3&(|n|>n_0).
 \end{cases}
\]
Indeed, for $n\ne0$ and an available derivative order $j\ge1$,
we have
\[
 |V_n|\le C\ang X^{-\rho}
          \left(\frac{A_1j^3}{|n|}\right)^j.
\]
Take $j=\lfloor c_4\min(|n|^{1/3},\sqrt r)\rfloor$, where
$c_4<d_1$ and $A_1c_4^3<1/2$. For frequencies with $j=0$, we use
$|V_n|\le\|V(R,\cdot,z)\|_\infty$.
For $|n|>n_0$ and large $r$, we have
$j\ge3$ and
\[
 \left(\frac{A_1j^3}{|n|}\right)^j
 =\left(\frac{A_1j^3}{n_0}\right)^j
     \left(\frac{n_0}{|n|}\right)^j
 \le \e^{-c_3\sqrt r}\left(\frac{n_0}{|n|}\right)^3.
\]
This uses only the stated finite number of weak derivatives.
For a shift by $n$, the phase difference is at most
$C\alpha |n|$ and also at most
$C\delta\min(|n|^{1/3},\sqrt r)$ by \eqref{vir:osc}.
Choose $\delta$ so that the exponential phase factor is
absorbed by half the Fourier decay. The shift expansion and
$|\e^v-1|\le|v|\e^{|v|}$ give
\begin{align*}
 \|V_F-V\|_\varphi
 &\le\sum_{n\ne0}|V_n|
          \sup_l|\e^{F_{l+n}-F_l}-1|\\
 &\le C\alpha\ang X^{-\rho}
 \left(\sum_{1\le|n|\le n_0}|n|\e^{-c_3|n|^{1/3}/2}
 +n_0^3\e^{-c_3\sqrt r/2}
      \sum_{|n|>n_0}|n|^{-2}\right)\\
 &\le C\alpha\ang X^{-\rho}
          (1+r^3\e^{-c_3\sqrt r/2})
 \le C\alpha\ang X^{-\rho}.
\end{align*}
For bounded $r$, use the total oscillation $O(\alpha)$.
These bounds prove both assertions.
\end{proof}

Combining Lemma~\ref{ang:bound} with Proposition~\ref{vir:bound},
we obtain exponential decay in all three variables.
\begin{proposition}\label{ang:exp}
Suppose the assumptions of Theorem~\ref{main:ang} hold and
$u\in D(H)$ satisfies $Hu=\lambda u$. Then
$\e^{d\ang X}u\in L^2$ for some $d>0$.
\end{proposition}
\begin{proof}
Choose $s<s_0<\min(1,\rho)$, $1/2<\rho'<\rho$, and fix $L$
large. For sufficiently small $\delta>0$, use $f=f_{s_0,L}$ and
\[
 \theta_Q(v)=\delta\int_1^v(1+w/Q)^{-2}\dd w,\ Q\ge1.
\]
For fixed $Q$, the phase is bounded. Since $t\ge c w_s$,
Lemma~\ref{ang:bound} applies. By \eqref{f:bounds}, the left
side of \eqref{vir:one} is bounded by
\[
 C_{s_0,L}\big(\ang X^{1/2-\rho}
       +\ang X^{s_0-\rho}+\ang X^{1/2-\rho'}\big),
\]
uniformly in $Q$. Choose $P$ large. On $B_P$,
\[
 \alpha^{-1/2}=\delta^{-1/2}t^{1/2}(1+t/Q)
 \le\delta^{-1/2}\ang P^{1/2}(1+\ang P).
\]
Thus, \eqref{vir:out} is uniform in $Q$. Fatou's lemma and
$\theta_Q(v)\to\delta(v-1)$ give
$\e^{d_0w_{s_0}}u\in L^2$ for some $d_0>0$.

To improve this estimate, take $f=f_{s,L'}$, with $L'$ large,
and choose a new coefficient $\delta$ in
$\theta(v)=\delta(v-1)$. Concavity and
Young's inequality give
\begin{align*}
 \sqrt{q_{s,L'}(z)}
 &\le C_s(L')^{1-s}|z|^s\\
 &\le\ang z^{s_0}
       +C_{s,s_0}(L')^{(1-s)s_0/(s_0-s)},\\
 s_l&\le Cw_{s_0}+C_{L'},
\end{align*}
where $C$ is independent of $L'$. Choose $\delta$ small with
$2C\delta<d_0$. For each fixed $L'$, this leaves a strict
exponential margin and supplies all moments required in
Proposition~\ref{vir:bound}.

The resulting virial estimate is uniform in $L'$. Indeed,
$t\ge c_sw_s$, $t\le\ang X$ and $\alpha=\delta/t$, so
Lemma~\ref{ang:bound} gives
\[
 \alpha^{-1/2}\|V_F\|_\varphi
       \le C\delta^{-1/2}\ang X^{1/2-\rho'}.
\]
Choose $P$ large independently of $L'$ for \eqref{vir:two}.
On $B_P$, $\alpha^{-1/2}\le\delta^{-1/2}\ang P^{1/2}$;
the bounds on $f'$ and $f'''$ are also uniform for large $L'$.
Consequently,
\[
 \sup_{L'\ge L_0}\|\e^{\delta(s_l-1)}u_l\|\le C_P.
\]
For each $l$ and $X$, we have $q_{s,L'}(z)\to z^2$ and
\[
 s_l\longrightarrow(b_l^2+z^2)^{1/2}\ge c\ang X.
\]
Fatou's lemma, including the sum in $l$, proves the assertion.
\end{proof}

The next example shows the role of the quantitative angular
bounds in Lemma~\ref{ang:bound}.
\begin{remark}\label{ang:limit}
Let $\sigma>3$ and let $\zeta\in C^\infty([0,1])$ be zero up
to $1/2$ and one from $3/4$ onwards. Put
\[
 V(X)=\ang X^{-\rho}\zeta(R/\ang X)
       \sum_{n\ge1}\e^{-n^{1/\sigma}}\cos(n\varphi).
\]
This smooth potential satisfies
$|\partial^\beta V|\le C_\beta\ang X^{-\rho-|\beta|}$
for every Cartesian multi-index $\beta$. Indeed, the angular
factor is smooth, and on the support, $R\asymp\ang X$.
Its angular bounds have order $\sigma$, since
\[
 \sum_{n\ge1} n^j\e^{-n^{1/\sigma}}
 \le C\sup_{x\ge0} x^{\sigma j}\e^{-x/2}
 \le C^{j+1}(j!)^\sigma .
\]
In the second step of Proposition~\ref{ang:exp}, fix $|z|\le1$
and let $l$ be the nearest integer to $BR^2/2$. Take
$n=\lfloor c_7 r^{3/2}\rfloor$ with $0<c_7<BK_0/4$.
For large $R$, both $l$ and $l+n$ are central. Consequently,
\[
 F_{l+n}-F_l=\frac{2\delta n}{B(s_{l+n}+s_l)}
                    \ge c_8\delta\sqrt r .
\]
The single matrix entry from $l$ to $l+n$ gives
\[
 \|V_F\|_\varphi\ge\tfrac12\ang X^{-\rho}
 \exp\big(c_8\delta\sqrt r-Cr^{3/(2\sigma)}\big).
\]
This tends to infinity for every $\delta>0$. Thus, even bounds
on all Cartesian derivatives with separate constants do not
suffice for \eqref{ang:two}. The spectral question for this
larger class remains open in the present argument.
\end{remark}

\section{Axial continuation and absence of eigenvalues}\label{cont:sec}
In this section, we increase the axial exponential rate to any
prescribed value and use a scalar axial estimate to exclude
eigenfunctions.
Retain $h_l$ from Section~\ref{vir:sec}. Fix
$0<T_0\le T\le T_1$, $Q\ge M\ge2$, $0<\nu<1$ and
$0<\delta'\le1$. Put
\[
 \Lambda_Q(v)=1+\log(1+v/Q),
 \theta_Q(v)=\delta'\int_0^v\Lambda_Q(w)^{-\nu}\dd w,
 \beta_Q(v)=1+\frac{\nu v}{(Q+v)\Lambda_Q(v)}.
\]
Direct differentiation gives
\begin{align*}
 v^j|(\theta_Q')^{(j)}(v)|
 &\le C_j\nu\theta_Q'(v),&1\le j&\le3,\\
 1\le\beta_Q(v)&\le1+\nu,&
 v^j|\beta_Q^{(j)}(v)|&\le C_j\nu,1\le j\le2.
\end{align*}
For fixed $Q$, we have $\theta_Q'(v)\to0$ at infinity.
Dominated convergence on bounded intervals also gives
\begin{equation}\label{cont:limits}
 \begin{aligned}
 \theta_Q(v)&=o(v)&&(v\to\infty,\ Q\mbox{ fixed}),\\
 \theta_Q(v)&\longrightarrow\delta'v&&(Q\to\infty,\ v\mbox{ fixed}).
 \end{aligned}
\end{equation}
For this section, write
\begin{align*}
 t&=(M^2+|X|^2)^{1/2},&
 s_l&=(M^2+z^2+h_l)^{1/2},&
 F_{\#,l}&=Tz+\theta_Q(s_l),\\
 a_l&=\theta_Q'(s_l)/s_l,&
 \alpha&=\theta_Q'(t)/t,&g_l&=T+a_lz,\\
 q_l&=\beta_Q(s_l)a_l/s_l^2,&
 q_X&=\beta_Q(t)\alpha/t^2,\\
 A&=H_0-\lambda-g^2,&
 J&=\{g,p\}-\tfrac c2\{a,S\}.
\end{align*}
The symbols $F_\#,a,g,q$ denote the corresponding diagonal
operators; $q_l$ is local to this section.
Since $|h_l-R^2|\le Cr^{3/2}$ and
$|(\log(\theta_Q'(v)/v))'|\le C/v$, for suitable constants
$0<c_*<1<C_*$, we have
\begin{equation}\label{cont:cmp}
 c_*t\le s_l\le C_*t,
 |s_l/t-1|+|a_l/\alpha-1|\le Ct^{-1/2}.
\end{equation}
The derivative bounds also give $|q_l-q_X|\le C\alpha t^{-5/2}$
uniformly in $l$.
The bound \eqref{vir:osc} holds with the present $\alpha$.
All constants below are uniform for $T\in[T_0,T_1]$ and
$\lambda$ in a fixed compact interval.
The next lemma gives a uniform lower bound for the conjugated free
operator by using the positive axial rate to control $pv$.

\begin{lemma}\label{cont:free}
Fix $\nu>0$ sufficiently small in terms of $c,T_0,T_1$,
and then fix $\delta'>0$ sufficiently small. There exist
$M_*\ge2$ and $c_6>0$ such that, for every $Q\ge M\ge M_*$
and every smooth compactly supported $v$ with finitely many
angular modes, we have
\[
 \|\e^{F_\#}(H_0-\lambda)\e^{-F_\#}v\|
 \ge c_6\big(\|Av\|+\|Jv\|+\|\sqrt\alpha\,v\|\big),
\]
where $c_6$ is independent of both $M$ and $Q$.
\end{lemma}
\begin{proof}
Put
\begin{align*}
 Z&=\|\sqrt\alpha\,v\|,&
 E&=\|Av\|+\|Jv\|+Z,\\
 Y&=\|\sqrt\alpha\,pv\|,&
 \omega&=\sqrt{\delta'}+M^{-1/2}.
\end{align*}
Using \eqref{vir:h} and the bounds on $\theta_Q',\beta_Q$, we obtain
\begin{align*}
 a_z&=-qz,&g_z&=a-qz^2,&
 |a_{zz}|+|g_{zzz}|&\le C\alpha/t^2,\\
 |\Delta_l a|&\le C\alpha/t^2,&
 |a_R|&\le C\alpha R/t^2,&
 |a_{RR}|+R^{-1}|a_R|&\le C\alpha\sqrt r/t^2.
\end{align*}
Set
\begin{align*}
 \mathcal P_\alpha(v)
 &=\|\sqrt{\alpha/r}\,(\Pi,p)v\|
   +\|\xi\sqrt{\alpha r}\,(\partial_R,p,\sqrt{U_l})v\|\\
 &+\|\xi r\sqrt\alpha\,v\|.
\end{align*}
The weighted kinetic estimates give
\begin{equation}\label{cont:ener}
 \mathcal P_\alpha(v)\le C(\|Av\|+Z),
 Y\le C\omega E.
\end{equation}
For the first bound, test with $\alpha v/r$ and $\alpha\xi^2rv$
as in Lemma~\ref{vir:kin}, using
\[
 |\nabla\sqrt\alpha|\le C\sqrt\alpha/t,
 \|\alpha\xi^2rv\|
 \le C\sqrt{\delta'/M}\|\sqrt\alpha\,\xi rv\|.
\]
The angular shifts commute with $\alpha$. The shifts of
$\Pi_x\pm\ii\Pi_y$ and the coefficient bounds above give
\[
 \|\{a,\Pi_x\}v\|
 \le C\sqrt{\delta'}\big(\mathcal P_\alpha(v)+Z\big),
 \|\sqrt\alpha\{a,S\}v\|
 \le C\delta'Z+C\delta'M^{-1/2}\mathcal P_\alpha(v).
\]
For the second bound in \eqref{cont:ener}, use
\[
 2gpv=Jv+\ii g_zv+\tfrac c2\{a,S\}v,
 g\ge T_0/2,|g_z|\le C\alpha,
 \alpha\le\delta'/M.
\]

Let $I$ be the indicator of $\{\xi_l=1\}\cup\{R\le2A_0\}$.
The radial derivatives vanish off $I$, and \eqref{cont:ener} gives
\[
 \|I\sqrt{\alpha r}\,\partial_Rv\|
       +\|I\sqrt{\alpha r}\,v\|\le CE.
\]
Since
\[
 [K,a]=-2a_R\partial_R-a_{RR}-R^{-1}a_R,
 [K,g]=z[K,a],
 \frac{r^{3/2}}{t^2}+\frac{\sqrt r}{t}\le\frac2{\sqrt M},
\]
we obtain
\begin{equation}\label{cont:kin}
 \|r\alpha^{-1/2}[K,a]v\|+
 \|\alpha^{-1/2}[K,g]v\|\le CM^{-1/2}E.
\end{equation}
The conjugation of $p^2$ is exact. The radial error is controlled
by \eqref{cont:ener}, $\alpha r\le\delta'$ and
\[
 |(F_\#)_R|\le CI\alpha R,
 |(F_\#)_{RR}|+R^{-1}|(F_\#)_R|\le CI\alpha\sqrt r.
\]
For adjacent central indices, we have
$F_{\#,l}-F_{\#,j}=(l-j)a_l/B+O(\alpha/t^2)$.
The error relative to the symmetric coefficient of $y$ is
$O(R(\alpha/t^2+\alpha^2))$. On the other pairs it is
$O(\alpha r)$, with both indices in $I$ for large $R$.
The remaining term $\ii c\{a,\Pi_x\}/(2B)$ is bounded by
$C\sqrt{\delta'}E$. As in Lemma~\ref{vir:error}, these bounds give
\begin{equation}\label{cont:err}
 \|(\e^{F_\#}(H_0-\lambda)\e^{-F_\#}-A-\ii J)v\|
 \le C\omega E.
\end{equation}

Using $\ii[H_0,S]=-c$, we obtain the exact identity
\begin{align}
 \ii[A,J]={}&c^2a+4p g_zp-g_{zzz}+4g^2g_z
       +\{\ii[K+\eps x,g],p\}\nonumber\\
 &+\tfrac c2\{a,\ii[g^2,S]\}
       -\tfrac c2\{\ii[A,a],S\}.\label{cont:comm}
\end{align}
We shall prove
\begin{equation}\label{cont:leading}
 \br{\ii[A,J]v,v}
 =c^2\|\sqrt a\,v\|^2+4\br{g^2g_zv,v}
          -c^2\|\sqrt{q_X}\,yv\|^2+O(\omega E^2).
\end{equation}
The derivative bounds and \eqref{cont:kin} give
\[
 |\br{(4p g_zp-g_{zzz})v,v}|
 \le C(Y^2+M^{-2}Z^2),
 \|\alpha^{-1/2}[K+\eps x,g]v\|\le CE.
\]
Here $|\Delta_lg|\le C\alpha/t$. The single shifts used in
\eqref{vir:comm} also give
\[
 \|\sqrt\alpha[g^2,S]v\|
 \le C\big(\|\sqrt\alpha\,(\alpha/t)\Pi v\|
             +\|\sqrt\alpha\,(\alpha r/t)v\|\big)
 \le C\delta'E.
\]
These terms contribute $O(\omega E^2)$ to \eqref{cont:leading}.

For the last anticommutator, put
\[
 \mathcal R_x=\ii\eps[x,a]-c q_Xy,
 \mathcal R_a=\ii[A,a]-c q_Xy.
\]
On central pairs $|j-l|=1$, we have
\begin{gather*}
 a_j-a_l=-(j-l)q_l/B+O(\alpha/t^4),\\
 x_{lj}=R/2,y_{lj}=\ii R(l-j)/2,
 |(\mathcal R_x)_{lj}|\le CR\alpha(t^{-4}+t^{-5/2}).
\end{gather*}
On the other pairs, $|(\mathcal R_x)_{lj}|\le C\alpha R/t^2$,
with the input in $I$ for large $R$. Since
$rR\le t^2$ and $r^2/t^2\le\sqrt r/\sqrt M$, we get
\[
 \|r\alpha^{-1/2}\mathcal R_xv\|
 \le CM^{-1/2}\big(Z+\|I\sqrt{\alpha r}\,v\|\big)
 \le CM^{-1/2}E.
\]
Using \eqref{cont:kin},
$[p^2,a]=-2\ii a_zp-a_{zz}$ and $r/t\le1$, we obtain
\[
 \|r\alpha^{-1/2}\mathcal R_av\|
 \le C\big(M^{-1/2}E+Y+Z/M\big)\le C\omega E.
\]
Moreover,
\[
 \|\sqrt\alpha\,r^{-1}Sv\|\le CE,
 \|\sqrt{q_X}\,yv\|\le CZ,
 \|\sqrt{q_X}\,\Pi_xv\|\le CM^{-1/2}E.
\]
Both $\mathcal R_a$ and $q_Xy$ are symmetric on the test space,
and $q_X$ commutes with $y$. Pairing in the reciprocal weights
$r/\sqrt\alpha$ and $\sqrt\alpha/r$, we therefore obtain
\[
 -\tfrac c2\br{\{\ii[A,a],S\}v,v}
 =-c^2\|\sqrt{q_X}\,yv\|^2+O(\omega E^2).
\]
This proves \eqref{cont:leading}.

Put $m_0=\min(c^2,4T_0^2)>0$. By \eqref{cont:cmp},
$|q_l-q_X|\le C\alpha t^{-5/2}$, $|g-T|\le C\delta'$
and $|y|\le R$, the leading coefficient of $\alpha|v|^2$
is bounded below, up to an $O(\omega)$ error, by
\begin{align*}
 &c^2\big(1-(1+\nu)R^2/t^2\big)
       +4T^2\big(1-(1+\nu)z^2/t^2\big)\\
 &\ge m_0-\nu(c^2+4T_1^2).
\end{align*}
Choose $\nu$ so that $\nu(c^2+4T_1^2)\le m_0/4$, then
$\delta'$ small and $M$ large. Using
\[
 \|(A+\ii J)v\|^2=\|Av\|^2+\|Jv\|^2+\br{\ii[A,J]v,v},
 E^2\le3(\|Av\|^2+\|Jv\|^2+Z^2),
\]
we absorb $C\omega E^2$ in \eqref{cont:leading}. Decreasing
$\omega$ once more, we absorb the error in \eqref{cont:err}.
The resulting positive lower bound depends only on the fixed
parameters and remains valid for all $Q\ge M\ge M_*$.
\end{proof}

We next absorb the potential outside a fixed ball.
Assume \eqref{real} and $\mathcal A_1$ on $|X|>P$, $P\ge1$.
If $\mathcal A_s$ holds there with $s<1$, it also gives
$\mathcal A_1$, since $w_s\le w_1$.
Choose $1/2<\rho'<\rho$ and put $\kappa=\rho'-1/2$.
The scalar factor $\e^{Tz}$ cancels in $V_{F_\#}$.
Since $\alpha w_1\le C\delta'$, after decreasing $\delta'$
if necessary, Lemma~\ref{ang:bound} gives
$\|V_{F_\#}\|_\varphi\le C\ang X^{-\rho'}$ on the exterior.
For $|X|\ge\max(M,P)$ and $Q\ge M$, we have
\[
 \alpha^{-1/2}\|V_{F_\#}\|_\varphi
 \le C(\delta')^{-1/2}t^{-\kappa}\Lambda_Q(t)^{\nu/2}
 \le C_\kappa(\delta')^{-1/2}M^{-\kappa},
\]
using
\[
 \sup_{\xi\ge1}\xi^{-\kappa}
       [1+\log(1+\xi)]^{1/2}<\infty.
\]
We also have, uniformly for $Q\ge M$,
\[
 \frac{t^{-1}}{\sqrt\alpha}
 =(\delta')^{-1/2}t^{-1/2}\Lambda_Q(t)^{\nu/2}
 \le C(\delta'M)^{-1/2}.
\]
Choose $M$ large and increase $P$ if necessary for exterior
absorption. Applying Lemma~\ref{cont:free} to
$v=\e^{F_\#}\xi u$, where $0\le\xi\le1$ is a smooth scalar
cutoff depending on $R,z$, we obtain
\begin{equation}\label{cont:est}
 \|t^{-1}\e^{F_\#}\xi u\|
 \le C\e^{CP}+C\|\e^{F_\#}[H_0,\xi]u\|.
\end{equation}
Here $\xi$ is compactly supported and $\|u\|=1$.
The interior term is bounded by $C\e^{CP}$, with constants
independent of $Q,T,P$ once $M$ is fixed.
The local $H^2$ argument of Lemma~\ref{vir:localphase}
applies unchanged: on each ball, $h_l=R^2$ for all but finitely
many $l$; near the axis, this equality holds for every $l$.
Smooth approximation and finite angular sums justify the test.

\Needspace{9\baselineskip}
We remove the spatial cutoff for fixed $Q$ before letting
$Q\to\infty$. The next lemma uses the global exponential bound
to increase the axial rate to any fixed value.

\begin{lemma}\label{cont:global}
Let $u$ be a normalized eigenfunction and suppose that
$\e^{d\ang X}u\in L^2$ for some $d>0$. Put $T_0=d/4$ and fix
$T_1>T_0$. Suppose that \eqref{cont:est} holds, with a fixed $P$, uniformly for $T\in[T_0,T_1]$, $Q\ge M$, and
\[
 F_{\#,l}=Tz+\theta_Q(s_l),
\]
where the smooth real functions $\theta_Q$ satisfy
$\theta_Q(v)=o(v)$ as $v\to\infty$ for each fixed $Q$,
and
\[
 \lim_{Q\to\infty}\theta_Q(v)=\delta'v\ (v\ge0).
\]
Then, for some $\gamma>0$, we have
\[
 \e^{T_1z+\gamma\ang X}u\in L^2.
\]
\end{lemma}
\begin{proof}
Fix
\[
 0<\gamma<\min\{d/4,\delta'c_*/8\},
 I_\gamma(T)=\|\e^{Tz+\gamma\ang X}u\|.
\]
All parameters in \eqref{cont:est}, including $M,P$, remain fixed.
Suppose $I_\gamma(T)<\infty$ for some $T\in[T_0,T_1]$.
For fixed $Q$, sublinearity and \eqref{cont:cmp} give
\begin{equation}\label{cont:sublinear}
 \theta_Q(s_l(X))\le C_Q+\gamma\ang X/4
\end{equation}
uniformly in $l,X$.
Choose $\chi\in C_c^\infty([0,\infty))$, $0\le\chi\le1$,
equal to one on $[0,1]$ and zero on $[2,\infty)$, and set
$\chi_L(X)=\chi(|X|/L)$, $L\ge4$. In the symmetric gauge,
\[
 [H_0,\chi_L]u=-2\nabla\chi_L\cdot\nabla u-(\Delta\chi_L)u,
 |\nabla\chi_L|\le C/L,\ |\Delta\chi_L|\le C/L^2.
\]
For $W_T=\e^{Tz+\gamma\ang X}$, we have
$|\nabla\log W_T|\le T_1+\gamma$. Applying \eqref{sd:local}
on unit balls with doubled balls of bounded overlap gives
\[
 \|W_T\nabla u\|_{L^2(\{L\le|X|\le2L\})}
 \le C\ang L^2 I_\gamma(T).
\]
Thus, for each fixed $Q$, we obtain
\begin{equation}\label{cont:cutofflimit}
 \|\e^{F_\#}[H_0,\chi_L]u\|
 \le C_Q\ang L^2\e^{-\gamma L/2}I_\gamma(T)
 \longrightarrow0\mbox{ as }L\to\infty.
\end{equation}
The angular phase is bounded above by the scalar weight in
\eqref{cont:sublinear}; the local $H^2$ approximation after
\eqref{cont:est} justifies its application to $\chi_Lu$.
First let $L\to\infty$ in \eqref{cont:est}:
\[
 \|t^{-1}\e^{Tz+\theta_Q(s_l)}u_l\|\le C_P,
 C_P=C\e^{CP},
\]
uniformly in $Q$. Then let $Q\to\infty$. Fatou's lemma for
the spatial integral and the sum in $l$ gives
\begin{equation}\label{cont:linearphase}
 \|t^{-1}\e^{Tz+\delta's_l}u_l\|\le C_P.
\end{equation}
Since
\[
 t\e^{4\gamma\ang X-\delta's_l}
 \le t\e^{-(\delta'c_*-4\gamma)t}\le C_\gamma,
\]
we obtain
\begin{equation}\label{cont:gain}
 \|\e^{Tz+4\gamma\ang X}u\|\le C_\gamma C_P.
\end{equation}
For $T\le T'\le\min(T+\gamma,T_1)$, we have
$T'z+\gamma\ang X\le Tz+2\gamma\ang X$, so
$I_\gamma(T')<\infty$.
The initial estimate gives $I_\gamma(T_0)<\infty$, since
$T_0+\gamma<d$. The finite iteration uses
\[
 T_j=\min(T_0+j\gamma,T_1),
 0\le j\le\left\lceil(T_1-T_0)/\gamma\right\rceil.
\]
This proves the lemma.
\end{proof}

To complete the absence argument, we use a scalar weight in
the axial variable. We give the estimate for an integrable
function $h$, so that it also applies to the logarithmic
endpoint in Section~\ref{log:sec}.
Let $h>0$ belong to $C^2(\R)\cap L^1(\R)$, with
$|h''|\le C_hh$ and $|V(X)|\le C_V\sqrt{h(z)}$. Define
\[
 \phi(0)=0,
 \phi'(z)=1+\int_{-\infty}^z h(v)\dd v,
 D_h=1+\int_\R h,1\le\phi'\le D_h.
\]
For $\tau>0$ and compactly supported $w\in H^2$,
conjugation of $H_0-\lambda$
gives $H_0-\lambda-\tau^2(\phi')^2+\ii\tau\{\phi',p\}$.
The commutator term satisfies
\[
 4\tau p h p+4\tau^3(\phi')^2h-\tau h''
 \ge(4\tau^3-C_h\tau)h\ge2\tau^3h
\]
if $\tau^2\ge C_h/2$. If also $\tau^{3/2}\ge\sqrt2 C_V$,
absorption of $V$ gives
\begin{equation}\label{end:phi}
 \|\sqrt h\,\e^{\tau\phi}w\|
 \le\sqrt2\,\tau^{-3/2}
          \|\e^{\tau\phi}(H-\lambda)w\|.
\end{equation}
The power weight corresponds to $h(z)=\ang z^{-2\rho}$ and
$D_h=D_\rho=1+\int_\R\ang v^{-2\rho}\dd v<\infty$.

Together with axial continuation, this estimate excludes an
eigenfunction. Indeed, suppose
\[
 \e^{d\ang X}u,\ \e^{T_1z+\gamma\ang X}u\in L^2,
 0<\gamma<d,\ T_1>\tau D_h.
\]
Since $\phi(0)=0$ and $1\le\phi'\le D_h$,
\[
 \e^{\tau\phi(z)}\le1+\e^{T_1z},
 \|\e^{\tau\phi+\gamma\ang X}u\|
 \le\|\e^{\gamma\ang X}u\|
       +\|\e^{T_1z+\gamma\ang X}u\|<\infty.
\]
For the cutoffs $\chi_L$ above, \eqref{sd:local} and the bounded
gradient of $\tau\phi+\gamma\ang X$ give
\begin{align}
 \|\sqrt h\,\e^{\tau\phi}\chi_Lu\|
 &\le\sqrt2\,\tau^{-3/2}
          \|\e^{\tau\phi}[H_0,\chi_L]u\|\nonumber\\
 &\le C\ang L^2\e^{-\gamma L/2}
          \|\e^{\tau\phi+\gamma\ang X}u\|
 \longrightarrow0.\label{cont:finalcutoff}
\end{align}
Here $\chi_Lu\in H^2$ is compactly supported. Fatou's lemma
gives $u=0$.

We can now prove the result under the angular assumptions.
\begin{proof}[Proof of Theorem~\ref{main:ang}]
By Proposition~\ref{spec:main}, it suffices to exclude a normalized
eigenfunction. Proposition~\ref{ang:exp} gives
$\e^{d\ang X}u\in L^2$ for some $d>0$.
Take $h(z)=\ang z^{-2\rho}$, choose $\tau$ as in
\eqref{end:phi}, and fix $T_0=d/4$ and
$T_1>\max(T_0,\tau D_\rho)$.
Choose $\nu$, $\delta'$ and $M$ in this order so that
\eqref{cont:est} holds uniformly for $T\in[T_0,T_1]$, $Q\ge M$,
with the exceptional radius $P$ fixed. Using \eqref{cont:limits}
in Lemma~\ref{cont:global}, we obtain
$\e^{T_1z+\gamma\ang X}u\in L^2$ with $0<\gamma<d$.
From \eqref{cont:finalcutoff}, we deduce that $u=0$.
\end{proof}

\section{Proof of Theorem~\ref{main:log}}\label{log:sec}
In this section, we prove Theorem~\ref{main:log} by adapting the
weighted estimates to logarithmic decay.
Outside the exceptional ball, axial symmetry gives $V_F=V$.
Write $\ell(v)=\log(\e+v)$ for $v\ge0$.

\begin{proof}[Proof of Theorem~\ref{main:log}]
For $\mu>1$, Proposition~\ref{spec:main} applies because
$\omega_1(L)\le C\ell(L)^{-\mu}$.
For $\mu>1/2$, \eqref{sd:hyp} holds, so every normalized
eigenfunction has all polynomial moments.
We first obtain an initial exponential estimate, using
$q,t,s_l,F_l,\alpha$ as in Section~\ref{vir:sec}.
Fix $0<\gamma<\min(1,2\mu-1)$ and define $f$ by
\[
 f(0)=0,
 f'(z)=\frac{\eta}{\ang z\,\ell(\ang z)^{1-\gamma}},
\]
where $\eta>0$ is small enough that $f'\le1$ and
$\|f'''\|_\infty\le c^2/4$. As $|z|\to\infty$,
\[
 |f(z)|\asymp\ell(\ang z)^\gamma,
 q(z)\asymp |z|\ell(\ang z)^\gamma.
\]
In particular,
\begin{align*}
 \frac{|f(z)|}{\sqrt{f'(z)}}
 &\le C\ang z^{1/2}\ell(\ang z)^{(1+\gamma)/2},\\
 \sqrt r\,|V|&\le C\ell(\ang X)^{-\mu},&
 \frac{|fV|}{\sqrt{f'}}
 &\le C\ell(\ang X)^{(1+\gamma)/2-\mu}=o(1).
\end{align*}
Use $\theta'(v)=\delta(1+v/Q)^{-2}$ in
Proposition~\ref{vir:bound}. The phase is bounded for fixed $Q$;
on the exterior, $V_F=V$ and \eqref{vir:one} holds with $P$
independent of $Q$. The interior bound in \eqref{vir:out} is uniform
for $Q\ge1$. Fatou's lemma as $Q\to\infty$ gives, for some $d>0$,
\[
 \e^{dW_\gamma}u\in L^2,
 W_\gamma=r+\sqrt{\ang z\,\ell(\ang z)^\gamma}.
\]

To obtain exponential decay in all three variables, take
$f=f_{1/2,L}$ from \eqref{f:family}, with $L$ large, and
$\theta'(v)=\delta$. Then
\[
 f'=(1+z^2/L^2)^{-3/2}>0,
 q_L=q_{1/2,L}=2L^2\big((1+z^2/L^2)^{1/2}-1\big)
       \le\min(z^2,2L|z|).
\]
For each fixed $L$, we have
\[
 s_l\le C_b r+\sqrt{2L|z|}
       \le C W_\gamma+C_L,
 F_l\le(d/2)W_\gamma+C_L
\]
if $\delta C<d/2$. Here $C$ is independent of $L$, since
$\ell(\ang z)^\gamma\to\infty$ as $|z|\to\infty$. This strict margin and
\eqref{sd:local} give the moments and derivative bounds required
in Proposition~\ref{vir:bound}.
On the exterior, $t\le\ang X$ and
\[
 \alpha^{-1/2}|V|
 \le C\delta^{-1/2}\ell(\ang X)^{-\mu}.
\]
Thus, \eqref{vir:two} holds with $P$ independent of $L$.
The bound $q_L\le z^2$ also makes the interior term in
\eqref{vir:out} uniform in $L$.
Since $q_L(z)\to z^2$ as $L\to\infty$, Fatou's lemma gives
$\e^{d'\ang X}u\in L^2$ for some $d'>0$.

For axial continuation, use the common phase of
Section~\ref{cont:sec}. For $|X|\ge M$, we obtain
\[
 \alpha^{-1/2}|V|
 \le C(\delta')^{-1/2}\ell(\ang X)^{\nu/2-\mu}.
\]
Since $\nu<1<2\mu$, the right side tends to zero uniformly
for $Q\ge M$. The absorption argument leading to
\eqref{cont:est} therefore applies. The limits in
\eqref{cont:limits} verify the phase assumptions of
Lemma~\ref{cont:global}.

It remains to apply the scalar axial estimate \eqref{end:phi}
with
\[
 h(z)=\ang z^{-1}\ell(\ang z)^{-2\mu},
 D_h=1+\int_\R h<\infty.
\]
Here $|h''|\le Ch$ and $|V(X)|\le C\sqrt{h(z)}$.
For the rate $d'$ obtained above, choose $\tau$ as in
\eqref{end:phi}, then fix $T_0=d'/4$ and
$T_1>\max(T_0,\tau D_h)$.
With this interval fixed, choose $\nu,\delta',M$ in this order
as in the preceding continuation estimate.
Lemma~\ref{cont:global} gives
$\e^{T_1z+\gamma_0\ang X}u\in L^2$ for some $0<\gamma_0<d'$.
Finally, \eqref{cont:finalcutoff} gives $u=0$.
\end{proof}

\section*{Use of artificial intelligence}

Several ideas in the proofs of the main results were developed through extensive discussions with ChatGPT (OpenAI). In particular, these discussions helped develop the weighted virial estimates, the angular conjugation method, and the exponential decay arguments. ChatGPT also assisted in examining the proofs, identifying relevant references, and drafting and revising the manuscript. The authors take full responsibility for the mathematical content of this paper.

\bibliographystyle{abbrv}

\end{document}